%% file: main.tex
\documentclass[11pt]{amsart}
\usepackage[margin=1.1in]{geometry}
\usepackage{amsmath,amssymb,amsthm,mathtools}
\usepackage{booktabs}
\usepackage{enumitem}
\usepackage[hidelinks]{hyperref}
\usepackage[capitalise,nameinlink]{cleveref}

\newtheorem{theorem}{Theorem}[section]
\newtheorem{proposition}[theorem]{Proposition}
\newtheorem{lemma}[theorem]{Lemma}
\newtheorem{corollary}[theorem]{Corollary}
\theoremstyle{definition}

\newtheorem{example}[theorem]{Example}
\newtheorem{remark}[theorem]{Remark}
\newtheorem{problem}[theorem]{Open problem}
\crefname{problem}{open problem}{open problems}
\Crefname{problem}{Open problem}{Open problems}

\newcommand{\PP}{\mathbb{P}}
\newcommand{\EE}{\mathbb{E}}

\newcommand{\cH}{\mathcal{H}}
\newcommand{\cD}{\mathcal{D}}
\newcommand{\one}{\mathbf{1}}
\newcommand{\Bst}{B^{*}}
\newcommand{\Sst}{S^{*}}
\DeclareMathOperator{\Bin}{Bin}

\title[Assembling ultimate genotypes by recombination]{How many offspring does it take to assemble an ultimate genotype?\\ Finite-budget, interference-robust and asymptotic bounds\\ for target assembly by meiotic recombination}

\author{Sibo Peng}
\address{Huazhong University of Science and Technology, Wuhan, China}
\email{kuhaizhongdebailanren@gmail.com}

\author{Shijiang He}
\address{Sichuan Agricultural University, Chengdu, China}
\email{13008179715@163.com}

\date{\today}

\begin{document}

\begin{abstract}
Hayes et al.\ (Nature Genetics, 2024) proposed assembling ``ultimate genotypes'' by stacking, through crossing and selection, the best haplotype segments present anywhere in a breeding population, and observed that this may take many generations. We formalise the underlying resource question as a stochastic control problem: given phased founder haplotypes, a recombination law and a target haplotype $\tau$, how many offspring $B$ (and how many generations $T$) does an arbitrary adaptive breeding strategy need in order to produce the homozygote $(\tau,\tau)$ with probability at least $s$?

For arbitrary founders and arbitrary non-uniform maps we prove strategy-free finite-budget upper bounds on the success probability. With independent marker intervals, every family of interior-disjoint \emph{missing fragments} of $\tau$ gives a product bound, and the largest such family has exactly $s_c-1$ members on a chromosome whose minimum founder-segment cover has $s_c$ pieces. Under \emph{arbitrary} crossover interference we prove a direction-corrected second-moment bound that uses only marginal and pairwise switch probabilities, and we show by an explicit example that marginal maps alone cannot give any $\Omega(m\log m)$ bound. For the stationary Gamma (counting) model the pairwise probabilities are computed exactly from a phase-type chain, and the resulting minimal budgets for $m\le 10^4$ markers are certified by outward-rounded interval arithmetic; they are insensitive to the interference parameter. For two complementary founders we determine the exact threshold $\lambda B/m=\ln m+x$ for collecting all target junctions (limit success $\exp(-e^{-x})$, attained by selfing a single $F_1$), and give an explicit unlimited-generation construction with budget $m(1+\ln m)^{3/2}\exp(\sqrt{2\ln 2\,\ln m})$.

On the generation axis we determine the exact minimax recombination bottleneck of depth-$T$ pedigrees, the fixed-$T$ law $\log B^*/(m\log m)\to 2/(2^{T-1}-1)$, and, for $T=\lfloor c\log_2 m\rfloor$ with fixed $c>1$, the budget exponent $\Phi(c)=\max\{2,\,3-3(c-1)/(\alpha-1)\}$ with $\alpha=1/\log_2\varphi$. At the integer endpoint $T=\lfloor\log_2 m\rfloor$ no budget exponent exists: it oscillates between at most $5$ and at least $8$. For $C$ chromosomes, the minimal number of generations is $1+\lceil\log_2K\rceil$, where $K$ is the size of a minimum founder cover of the recombination blocks. In a stacking model, combining $C$ finished chromosomes in $T_{\min}+\Delta$ generations costs $\exp\Theta(\log C+C/(\Delta+1))$ births, and an explicit overlapping-interval schedule stacks them in $2C-1$ generations with $O(C^2)$ births. We also give non-asymptotic generation--population bounds and exact polynomial algorithms for the design problems that arise for a given founder panel (optimal fragment covers, recombination-aware haplotype choice, and cold-first editing).
\end{abstract}

\maketitle
\tableofcontents

\input{sec_intro}
\input{sec_model}
\input{sec_lower}
\input{sec_interference}
\input{sec_generations}
\input{sec_unlimited}
\input{sec_stacking}
\input{sec_design}
\input{sec_extensions}
\input{sec_discussion}

\appendix
\input{sec_appendix}

\section*{Declaration of generative AI and AI-assisted technologies}
During the preparation of this work the authors used GPT-6.2 Sol and GPT-6.2 Astra (OpenAI) to explore proof strategies, check derivations and computations, and improve the readability and language of the manuscript. After using these tools, the authors reviewed, verified and edited all content, including every statement and proof, and take full responsibility for the content of the publication.

\bibliographystyle{amsplain}
\bibliography{refs}

\end{document}

%% file: sec_intro.tex
\section{Introduction}\label{sec:intro}

Genomic prediction makes it possible to evaluate, segment by segment, the haplotypes present in a breeding population. Hayes et al.~\cite{Hayes2024} proposed to assemble in silico an \emph{ultimate genotype}---the genotype that carries, in every genomic block, the best haplotype available anywhere in the population---and then to realise it by crossing and selection, by accelerated recombination, or by editing. They noted that assembling such a genotype by conventional crossing ``may take many generations''. That statement raises precise mathematical questions which, to our knowledge, have not been answered in this generality: how many offspring must be raised, and how many generations must elapse, before a target haplotype that is scattered over many founders can be made homozygous, when the breeder may adapt every decision to everything observed so far?

Classical marker-assisted gene pyramiding theory computes success probabilities and population sizes for a \emph{given} crossing scheme \cite{Servin2004,Hospital1997}, optimises schemes within restricted classes \cite{Canzar2011,ElKebir2015,DeBeukelaer2015,Han2021}, or minimises the number of generations under a deterministic ``at most one designated crossover per gamete'' model \cite{Davis2023,Davis2025}. Here we instead bound the optimum over \emph{all} adaptive strategies, with the total number of births as the resource, and we treat arbitrary founder panels, arbitrary non-uniform recombination maps and arbitrary crossover interference.

\subsection*{Model in one paragraph}
Markers lie on chromosomes; each founder is a diploid individual with known phased haplotypes. A gamete chooses its starting homolog by a fair coin and then switches homolog across marker intervals according to a switch law (independent intervals, or any law with crossover interference). A birth consumes one unit of budget and combines two gametes from two (possibly identical) chosen parents. The breeder may observe all phased genotypes, keep and reuse any individual, self or outcross, and stop at any time. The goal is the homozygote $(\tau,\tau)$ for a prescribed target haplotype $\tau$. \Cref{sec:model} gives the formal definitions.

\subsection*{Main results}
\begin{enumerate}[leftmargin=*]
\item \textbf{Strategy-free finite-budget bounds} (\cref{sec:lower}). Call a stretch of $\tau$ a \emph{missing fragment} if no founder haplotype carries it. For independent intervals, any family $\cD$ of missing fragments with pairwise disjoint interiors gives
\[
\Sst(B)\le\prod_{I\in\cD}\Big[1-\prod_{g\in I^\circ}(1-r_g)^{2B}\Big]
\]
(\cref{thm:fragment}). The largest such family on a chromosome has exactly $s_c-1$ members, where $s_c$ is the minimum number of founder segments covering $\tau$ there, and it is found greedily (\cref{lem:packing}). Bounds that use only missing adjacent pairs can be arbitrarily weaker (\cref{ex:pairs-weak}).
\item \textbf{Arbitrary interference} (\cref{thm:A}). Without any independence between intervals,
\[
\Sst(B)\le1-\max\Big\{\frac{\mu_B^2}{\mu_B+2D_B},\ \mu_B-D_B\Big\},
\]
where $\mu_B=\sum_{j\in J}(1-r_j/2)^{2B}$ and $D_B=\sum_{i<j}(1-\tfrac{r_i+r_j}{2}+\tfrac{p_{ij}}{2})^{2B}$ involve only the marginal switch rates $r_j$ and the pairwise joint rates $p_{ij}$. Marginal maps alone do not suffice for any $\Omega(m\log m)$ bound (\cref{prop:allswitch}).
\item \textbf{Gamma interference} (\cref{sec:interference}). The pairwise rates are given exactly by a $2\nu$-state phase chain. Interval-arithmetic certificates show that the minimal budgets implied by \cref{thm:A} for $m\in\{10,10^2,10^3,10^4\}$ equally spaced markers are $51$, $755$, $9874$ or $9875$, and $121{,}797$, for every $\nu\in\{1,2,3,4,6,8,11\}$ (\cref{tab:cert}).
\item \textbf{Exact covering threshold} (\cref{thm:threshold}). For two complementary founders and $r=\lambda/m$, with $\lambda B/m=\ln m+x+o(1)$, the best probability of having formed every target junction tends to $\exp(-e^{-x})$, and selfing a single $F_1$ attains it. Hence $\Bst\ge(m/\lambda)[\ln m-\ln(-\ln s)-o(1)]$ for every number of generations.
\item \textbf{Generations} (\cref{sec:generations}). For depth-$T$ pedigrees we determine the exact minimax number of designated switches per offspring: it involves Fibonacci numbers when that number is $1$, and equals $\lceil 2(m-1)/(2^{T-1}-1)\rceil$ otherwise (\cref{thm:JmT}). Consequences:
\begin{itemize}
\item the fixed-$T$ law $\log\Bst/(m\log m)\to2/(2^{T-1}-1)$ (\cref{thm:fixedT});
\item for $T=\lfloor c\log_2m\rfloor$ and every fixed $c>1$, the budget exponent $\Phi(c)=\max\{2,\,3-3(c-1)/(\alpha-1)\}$, where $\varphi$ is the golden ratio and $\alpha=1/\log_2\varphi$ (\cref{thm:Phi});
\item at $T=\lfloor\log_2 m\rfloor$ the budget exponent does not converge (\cref{thm:endpoint});
\item non-asymptotic two-sided generation--population bounds (\cref{sec:P4}).
\end{itemize}
\item \textbf{Several chromosomes} (\cref{sec:stacking}). The minimal number of generations equals $1+\lceil\log_2K\rceil$, where $K$ is the minimum number of founders whose homologs jointly cover every recombination block of $\tau$ (\cref{prop:Tmin}). A potential counting missing whole target chromosomes gives a generation-dependent bound for every strategy (\cref{prop:Dbound}). In a stacking model, where every finished chromosome is transmitted from a heterozygote with probability $q_c$, $\log\Bst=\Theta\big(\log C+C/(T-T_{\min}+1)\big)$ (\cref{thm:stackTheta}): stacking $C$ chromosomes at polynomial cost needs $\Theta(C/\log C)$ generations beyond the minimum. An explicit overlapping-interval schedule does it in $2C-1$ generations with $O(C^2/q^2)$ births (\cref{prop:intervals}).
\item \textbf{Unlimited generations} (\cref{thm:unlimited}). The budget satisfies $\Bst\le C\,m(1+\ln m)^{3/2}\exp(\sqrt{2\ln2\,\ln m})$. Whether a fixed power of $\ln m$ suffices remains open (\cref{prob:H}).
\item \textbf{Design algorithms for a given panel} (\cref{sec:design}). Exact dynamic programmes cover three problems:
\begin{itemize}
\item the fragment cover that minimises the summed reciprocal junction-window recombination (\cref{thm:optcover});
\item the recombination-aware choice of block haplotypes (\cref{prop:viterbi});
\item cold-first editing, which is optimal for product-form bounds (\cref{prop:edits}).
\end{itemize}
\end{enumerate}

All bounds in \cref{sec:lower,sec:interference,sec:generations,sec:unlimited,sec:stacking} hold for every adaptive strategy. In particular, a strategy may reuse individuals, choose parents in response to anything observed, and stop early. The constructions are explicit and charge every failed offspring.

%% file: sec_model.tex
\section{Model}\label{sec:model}

\subsection{Genomes, founders and targets}
There are $C$ chromosomes; chromosome $c$ carries ordered markers $(c,1),\dots,(c,m_c)$, and $m=\sum_c m_c$. A \emph{gap} is a pair of consecutive markers on the same chromosome; we write $g=(c,i)$ for the gap between $(c,i)$ and $(c,i+1)$, and $G$ for the set of all gaps. A \emph{haplotype} is a map $h$ from markers to a finite alphabet $\mathcal A$. For a set $I$ of consecutive markers on one chromosome, $I^\circ\subseteq G$ denotes the gaps between consecutive markers of $I$ (its \emph{interior}).

A \emph{founder} is a diploid individual whose two homologs belong to a finite set $\cH_0$ of phased haplotypes; founders may be heterozygous and their number is arbitrary. The \emph{target} is a haplotype $\tau$, and the goal is an individual with genotype $(\tau,\tau)$.

\subsection{Meiosis}
Let $x=(h^{0},h^{1})$ be a parent. On each chromosome $c$, a gamete is formed from a \emph{starting coin} $\sigma_c\in\{0,1\}$ and a \emph{switch vector} $X^{(c)}=(X_g)_{g\in G_c}\in\{0,1\}^{G_c}$; the gamete carries, at marker $(c,i)$, the allele $h^{\eta_i}_{(c,i)}$ with
\[
\eta_1=\sigma_c,\qquad \eta_{i+1}=\eta_i\oplus X_{(c,i)}.
\]
\textbf{Assumptions.} (M1) $\sigma_c$ is a fair coin independent of $X^{(c)}$ (no meiotic drive). (M2) The pairs $(\sigma_c,X^{(c)})$ are independent across chromosomes, and $X^{(c)}$ has a fixed law $\mathsf P_c$ on $\{0,1\}^{G_c}$, the \emph{switch law}. (M3) Different gametes are independent, and a gamete's randomness is independent of everything that happened before it was formed.

We write
\[
r_g=\PP(X_g=1),\qquad p_{gg'}=\PP(X_g=X_{g'}=1)\quad(g\neq g'),
\]
and put $p_{gg'}=r_gr_{g'}$ when $g,g'$ lie on different chromosomes. The \emph{independent model} is the case where the $X_g$, $g\in G$, are independent; arbitrary dependence within a chromosome is called \emph{interference}. In the \emph{benchmark model} there is one chromosome with $m$ markers, $r_g=r=\lambda/m$ with $\lambda>0$ fixed, intervals are independent, the two founders are homozygous for complementary haplotypes $a=(1,0,1,0,\dots)$ and $b=(0,1,0,1,\dots)$, and $\tau=(1,\dots,1)$. Encoding each allele by the founder it came from, founders have constant \emph{source strings} and the target has an alternating source string.

\subsection{Strategies, budgets and generations}
A \emph{birth} chooses an ordered pair of existing individuals (founders or earlier offspring, possibly the same individual twice), forms one gamete from each, and creates the offspring carrying the two gametes. A \emph{strategy} is a rule that, given the complete history (all phased genotypes and pedigree so far, plus any auxiliary randomisation), decides whether to stop and otherwise which pair to mate. The breeder may observe all phased genotypes; this is the most informative observation model, so lower bounds proved for it hold a fortiori for less informative ones.

Founders have generation $0$, and an offspring has generation $1+\max$ of its parents' generations. A strategy with budget $B$ performs at most $B$ births. A strategy with $T$ generations may only create individuals of generation at most $T$.

For $s\in(0,1)$ we write
\[
\Sst(B)=\sup_{\pi}\PP_\pi\{(\tau,\tau)\text{ is produced}\},\qquad
\Bst(s)=\min\{B:\Sst(B)\ge s\},
\]
and $\Sst(B,T)$, $\Bst(T,s)$ for the versions restricted to $T$ generations. When the failure probability $\delta=1-s$ is more natural, we also write $\Bst(T,\delta)$.

\subsection{Two elementary tools}

\begin{lemma}[Canonical coupling]\label{lem:coupling}
Fix $B$. Let $(\sigma_{b,k},X_{b,k})_{1\le b\le B,\ k\in\{1,2\}}$ be independent copies of the gamete randomness (one pair of starting coins and switch vectors per chromosome), drawn before the breeding starts and independent of any auxiliary randomisation. Any strategy with budget $B$ can be realised by using $(\sigma_{b,1},X_{b,1})$ and $(\sigma_{b,2},X_{b,2})$ for the two gametes of its $b$-th birth, and by ``padding'' with dummy births after it stops. The resulting process has the same law as the original one. In particular, every event determined by the switch array $(X_{b,k})$ alone has the same probability under every strategy.
\end{lemma}

\begin{proof}
By (M3), the randomness of the $b$-th birth's gametes is independent of the history up to the moment the parents are chosen, and has the same law whichever parents are chosen. Hence revealing a pre-drawn independent copy at that moment reproduces the conditional law of the original process step by step. Padding does not affect the event of success before stopping.
\end{proof}

\begin{lemma}[First formation]\label{lem:first}
Let $I$ be a set of consecutive markers on one chromosome such that no founder haplotype agrees with $\tau$ on all of $I$. If $(\tau,\tau)$ is produced, then some gamete formed during breeding has $X_g=1$ for some $g\in I^\circ$. More precisely, the first gamete (in birth order) that agrees with $\tau$ on $I$ has such a switch.
\end{lemma}

\begin{proof}
A haplotype agreeing with $\tau$ on $I$ exists at the end, and no founder haplotype has this property, so there is a first gamete with it. If this gamete had no switch in $I^\circ$, then all markers of $I$ were copied from one homolog of its parent. That homolog is a founder haplotype or an earlier gamete, and it agrees with $\tau$ on $I$, which contradicts minimality.
\end{proof}

For a gap $g=(c,i)$, call $g$ a \emph{required junction} if no founder haplotype carries the pair $(\tau_{(c,i)},\tau_{(c,i+1)})$. Let $J$ be the set of required junctions; these are exactly the missing fragments of length $2$.

%% file: sec_lower.tex
\section{Strategy-free lower bounds for arbitrary founders}\label{sec:lower}

\subsection{Missing fragments under independent intervals}

A \emph{missing fragment} is a set $I$ of at least two consecutive markers on one chromosome on which no founder haplotype agrees with $\tau$. It is \emph{minimal} if the two sets obtained by deleting either end marker are not missing. A family $\cD$ of missing fragments is \emph{interior-disjoint} if the sets $I^\circ$, $I\in\cD$, are pairwise disjoint.

\begin{theorem}[Fragment bound]\label{thm:fragment}
In the independent model, for every interior-disjoint family $\cD$ of missing fragments and every $B$,
\begin{equation}\label{eq:fragment}
\Sst(B)\le\prod_{I\in\cD}\Big[1-\prod_{g\in I^\circ}(1-r_g)^{2B}\Big].
\end{equation}
\end{theorem}

\begin{proof}
By \cref{lem:first}, success implies the event $E_I=\{\exists\,b,k,\ g\in I^\circ:\ X_{b,k,g}=1\}$ for every $I\in\cD$. These events are determined by the switch array of \cref{lem:coupling}. Since the coordinates $X_{b,k,g}$ are independent and the sets $I^\circ$ are disjoint, the events $E_I$ are independent, and $\PP(E_I)=1-\prod_{g\in I^\circ}(1-r_g)^{2B}$.
\end{proof}

Taking $\cD=\{\{g\}:g\in J\}$, i.e.\ the missing adjacent pairs, gives the following corollary.

\begin{corollary}[Junction coupon bound]\label{cor:junction}
In the independent model,
\[
\Sst(B)\le\prod_{j\in J}\big[1-(1-r_j)^{2B}\big].
\]
Consequently $\Sst(B)\ge s$ forces $\sum_{j\in J}(1-r_j)^{2B}\le-\ln s$. Since $-\ln(1-r)\le 2(\ln 2)r$ for $r\in[0,1/2]$, it also forces $\sum_{j\in J}\exp(-4(\ln 2)Br_j)\le-\ln s$.
\end{corollary}

\begin{proof}
Apply $1-x\le e^{-x}$ to each factor and take logarithms. The last inequality uses concavity of $r\mapsto-\ln(1-r)$ on $[0,1/2]$ and its value $\ln 2$ at $r=1/2$.
\end{proof}

How large can $\cD$ be? Fix a chromosome and say that a set of consecutive markers is \emph{present} if some founder haplotype agrees with $\tau$ on it. Let $s_c$ be the minimum number of consecutive present sets that partition the chromosome's markers. Such a partition exists if every single marker is present.

\begin{lemma}[Packing equals covering]\label{lem:packing}
On each chromosome, the maximum size of an interior-disjoint family of missing fragments equals $s_c-1$. A maximum family can be taken to consist of minimal missing fragments, and is obtained greedily: list the minimal missing fragments by increasing right end, and accept a fragment whenever its interior is disjoint from the interiors of the fragments already accepted.
\end{lemma}

\begin{proof}
Identify a partition into $s$ present sets with its set $Z$ of $s-1$ cut gaps; the partition is valid if and only if every missing fragment $I$ satisfies $I^\circ\cap Z\neq\emptyset$, i.e.\ $Z$ pierces all interiors of missing fragments (a set of consecutive markers containing no cut is a subset of one present block). Hence $s_c-1$ is the minimum number of gaps piercing the family $\{I^\circ\}$, a family of intervals in the linearly ordered set of gaps. Every interior-disjoint family needs one distinct piercing gap per member, so its size is at most $s_c-1$. Conversely, the classical greedy argument for intervals on a line shows that the earliest-right-end greedy family $\mathcal G$ is maximum and that the right end-gaps of its members pierce all interiors. Indeed, a missing fragment not pierced by those gaps would have been accepted. Hence $|\mathcal G|\ge s_c-1$. Every missing fragment contains a minimal one, so restricting to minimal fragments loses nothing.
\end{proof}

\begin{example}[Junction bounds can be arbitrarily weak]\label{ex:pairs-weak}
Take four markers on one chromosome, target $1111$, homozygous founders $1100$, $0110$ and $0001$, and switch rates $(r_1,r_2,r_3)=(\varepsilon,\varepsilon,1/2)$. Only the third gap is a required junction, so \cref{cor:junction} gives a budget bound independent of $\varepsilon$. But $\{1,2,3\}$ is a missing fragment with interior $\{1,2\}$, so \cref{thm:fragment} gives $\Sst(B)\le1-(1-\varepsilon)^{4B}$ and $\Bst(s)\ge\ln(1-s)/(4\ln(1-\varepsilon))\to\infty$ as $\varepsilon\downarrow0$. Thus no function of $m$ bounds the ratio between the true optimum and the junction bound, even when every $r_g>0$ and the target is reachable.
\end{example}

\subsection{A direction-corrected bound under arbitrary interference}

The junction bound counts every switch at $j$. Only one switching direction can create the target pair, however, and this halves the effective rate. The next theorem exploits this and drops independence between intervals altogether.

\begin{theorem}[Direction-corrected bound; arbitrary interference]\label{thm:A}
Assume only (M1)--(M3). For every strategy and every $B$,
\begin{equation}\label{eq:thmA}
\Sst(B)\le1-\max\Big\{\frac{\mu_B^2}{\mu_B+2D_B},\ \mu_B-D_B\Big\},
\end{equation}
where
\[
\mu_B=\sum_{j\in J}\Big(1-\frac{r_j}{2}\Big)^{2B},\qquad
D_B=\sum_{\{i,j\}\subseteq J}\Big(1-\frac{r_i+r_j}{2}+\frac{p_{ij}}{2}\Big)^{2B}.
\]
In particular, $\Sst(B)\le1-(1-r_j/2)^{2B}$ for each $j\in J$, so $\Bst(s)\ge\max_{j\in J}\ln(1-s)/(2\ln(1-r_j/2))\approx 2.996/\min_j r_j$ at $s=0.95$.
\end{theorem}

\begin{proof}
Use \cref{lem:coupling} with exactly $2B$ gametes.

\emph{Designated direction.} For each gamete and each $j=(c,i)\in J$, designate one homolog $d_j$ of the chosen parent as follows. If exactly one homolog carries $\tau_{(c,i)}$ at $(c,i)$, take that one; otherwise take homolog $0$. The designation depends only on the past and on the chosen parent. Say the gamete \emph{hits} $j$ if it is at homolog $d_j$ at marker $(c,i)$ and $X_j=1$.

\emph{Every first formation is a hit.} Consider the first gamete carrying the pair $(\tau_{(c,i)},\tau_{(c,i+1)})$ at $j$. Before it, no existing haplotype carries this pair. If both homologs of its parent carried $\tau_{(c,i)}$ at $(c,i)$, neither would carry $\tau_{(c,i+1)}$ at $(c,i+1)$, and the gamete could not obtain the pair. So exactly one homolog carries $\tau_{(c,i)}$; the gamete must be on it at $(c,i)$ and must then switch. That is a hit.

\emph{Single gaps.} The homolog index at $(c,i)$ equals $\sigma_c\oplus\bigoplus_{i'<i}X_{(c,i')}$. By (M1) it is a fair coin independent of $X^{(c)}$. Hence, conditionally on the whole past and the parent choice, the gamete hits $j$ with probability exactly $r_j/2$. Let $U$ be the number of $j\in J$ never hit by the $2B$ gametes. Multiplying conditional probabilities gives $\PP(j\text{ never hit})=(1-r_j/2)^{2B}$ and $\EE U=\mu_B$, with no assumption on the joint law of switches.

\emph{Pairs.} For $i\neq j$ on the same chromosome, the homolog index at $j$ is determined by the index at $i$ and the switch vector; the index at $i$ is a fair coin independent of the switch vector. Hence $\PP(\text{hit }i\text{ and }j\mid\text{past})\le\tfrac12p_{ij}$. On different chromosomes the two events are independent with probability $r_ir_j/4\le\tfrac12p_{ij}$. Therefore
\[
\PP(\text{neither }i\text{ nor }j\text{ hit}\mid\text{past})\le1-\frac{r_i+r_j}{2}+\frac{p_{ij}}{2},
\]
and multiplying along the $2B$ gametes gives $\EE\binom U2\le D_B$.

\emph{Conclusion.} Success requires $U=0$. The second-moment inequality gives $\PP(U>0)\ge(\EE U)^2/\EE U^2\ge\mu_B^2/(\mu_B+2D_B)$, and the Bonferroni inequality gives $\PP(U>0)\ge\EE U-\EE\binom U2\ge\mu_B-D_B$.
\end{proof}

\begin{remark}
For independent intervals, $p_{ij}=r_ir_j$ and the bound reduces to the direction-corrected coupon bound. Compared with \cref{cor:junction}, the leading coefficient of the budget doubles: \cref{cor:junction} gives $\Bst\gtrsim(m/2\lambda)\ln m$ in the benchmark model, while \cref{thm:A} and \cref{thm:threshold} give $(m/\lambda)\ln m$.
\end{remark}

\subsection{Marginal maps do not determine the budget}

\begin{proposition}[Exact covering formula]\label{prop:IE}
Under (M1)--(M3), let $a(I)=\PP(X_g=0\ \forall g\in I)$ for $I\subseteq J$. Then for every strategy
\[
\Sst(B)\le\sum_{I\subseteq J}(-1)^{|I|}a(I)^{2B},
\]
and the right-hand side is the exact probability that every $j\in J$ is switched by at least one of $2B$ independent gametes.
\end{proposition}

\begin{proof}
\Cref{lem:first} with fragments of length $2$, \cref{lem:coupling} and inclusion--exclusion.
\end{proof}

\begin{proposition}[No $\Omega(m\log m)$ bound from marginals]\label{prop:allswitch}
In the benchmark setting, replace independent switching by the following law: with probability $1-r$ no gap switches, and with probability $r$ all gaps switch, so that every marginal rate is $r=\lambda/m$. Then for every fixed $\delta\in(0,1)$ the target homozygote is produced with probability at least $1-\delta$ using $O_{\lambda,\delta}(m)$ births.
\end{proposition}

\begin{proof}
Produce one $F_1$ (one birth). Each of its gametes is the alternating target haplotype with probability $r/2$: all gaps must switch, and the start must be correct. Self the $F_1$ for $N_1=\lceil\ln(2/\delta)/(-2\ln(1-r/2))\rceil=O(m)$ births. With probability at least $1-\delta/2$ some offspring carries $\tau$. Selfing that offspring yields $(\tau,\tau)$ with probability at least $(1-r)^2/4$ per birth, so $N_2=O(1)$ further births succeed with probability at least $1-\delta/2$.
\end{proof}

Under this law $\sum_{j\in J}e^{-cBr_j}\to\infty$ for every fixed $c$ when $B=O(m)$, so no bound of the form of \cref{cor:junction} holds under arbitrary interference. \Cref{thm:A} remains valid here; its pairwise term reflects the correlation $p_{ij}=r$.

\subsection{The exact covering threshold}

\begin{theorem}[Covering threshold]\label{thm:threshold}
Consider the independent model with arbitrary founders, and a sequence of instances and budgets such that
\[
B\max_{j\in J}r_j^2\to0,\qquad \max_{j\in J}e^{-Br_j}\to0,\qquad \sum_{j\in J}e^{-Br_j}\to\mu\in[0,\infty).
\]
Then $\limsup\Sst(B)\le e^{-\mu}$. If there are two founders homozygous for complementary source strings (as in the benchmark model), the probability that a single $F_1$ selfed $B-1$ times forms every target junction tends to $e^{-\mu}$. In the benchmark model with $\lambda B/m=\ln m+x+o(1)$ this limit is $\exp(-e^{-x})$, and
\[
\Bst(s)\ge\frac{m}{\lambda}\big[\ln m-\ln(-\ln s)-o(1)\big]
\]
for every number of generations.
\end{theorem}

\begin{proof}
Let $U$ count the junctions never hit, as in the proof of \cref{thm:A}. Fix $k$ and a set $S\subseteq J$ with $|S|=k$. Given any past, the probability $u_S$ that the next gamete hits some $j\in S$ satisfies
\[
\tfrac12\sum_{j\in S}r_j-\binom k2 r_{\max}^2\ \le\ u_S\ \le\ \tfrac12\sum_{j\in S}r_j,
\]
by the union bound and the Bonferroni inequality, using $\PP(\text{hit }i,j)\le\tfrac12 r_ir_j\le r_{\max}^2$ under independence. Multiplying over $2B$ gametes and using $Br_{\max}^2\to0$,
\[
\PP(\text{no }j\in S\text{ hit})=(1+o(1))\prod_{j\in S}e^{-Br_j},
\]
uniformly in $S$ and in the strategy. Writing $y_j=e^{-Br_j}$, we get $\EE\binom Uk=(1+o(1))e_k(y)$, where $e_k$ is the elementary symmetric polynomial. Moreover $|e_k(y)-(\sum y_j)^k/k!|\le\binom k2\max_j y_j(\sum_j y_j)^{k-1}\to0$. Hence $\EE\binom Uk\to\mu^k/k!$ for each fixed $k$. The Bonferroni inequalities $\PP(U=0)\le\sum_{k=0}^{2\ell}(-1)^k\EE\binom Uk$ for every $\ell$ give $\limsup\PP(U=0)\le e^{-\mu}$. Success requires $U=0$.

For the $F_1$: its homologs are constant and complementary, so at every gap exactly one homolog carries the left target allele, and a hit is the same as forming the target pair. The two-sided estimate above together with the odd and even Bonferroni inequalities gives $\PP(U=0)\to e^{-\mu}$ for the actual coverage; replacing $B$ by $B-1$ does not change the limit.

In the benchmark model $\sum_j e^{-Br}=(m-1)e^{-\ln m-x+o(1)}\to e^{-x}$ and $Br^2=O(\ln m/m)$. The budget statement follows by comparing with budgets whose constant term is slightly above or below $-\ln(-\ln s)$, since the limit curve $\exp(-e^{-x})$ is strictly increasing. The generation number never enters the argument.
\end{proof}

\begin{remark}[Weak dependence]\label{rem:weakdep}
The proof of the upper bound in \cref{thm:threshold} uses independence only through $\PP(X_i=X_j=1)\le Cr_ir_j$ for $i\ne j\in J$, with $C$ fixed. The conclusion $\limsup\Sst(B)\le e^{-\mu}$ therefore holds for every interference model satisfying this pairwise condition; \cref{lem:gamma-weak} verifies it for the Gamma model.
\end{remark}

%% file: sec_interference.tex
\section{Crossover interference: the Gamma model}\label{sec:interference}

\subsection{The model and its pairwise switch probabilities}
We use the stationary Gamma (``counting'' or $\chi^2$) model \cite{FossEtAl1993,ZhaoSpeedMcPeek1995,McPeekSpeed1995,BromanWeber2000}. Along a chromosome, measured in genetic length, chiasmata form a stationary renewal process with $\mathrm{Gamma}(\nu,\nu\kappa)$ inter-arrival distances (integer shape $\nu\ge1$, chiasma rate $\kappa$). There is no chromatid interference, so each chiasma is a crossover on a given gamete independently with probability $1/2$. A gamete switches homolog in an interval if and only if the number of crossovers in it is odd. The case $\nu=1$ is the no-interference (Haldane) model.

For integer $\nu$ the inter-arrival law is the sum of $\nu$ independent $\mathrm{Exp}(\nu\kappa)$ phases. Let $Q$ be the generator on the $2\nu$ states (parity $h\in\{0,1\}$, phase $k\in\{0,\dots,\nu-1\}$):
\begin{itemize}
\item from phase $k<\nu-1$, move to phase $k+1$ at rate $\nu\kappa$, keeping the parity;
\item from phase $\nu-1$, move to phase $0$ at rate $\nu\kappa$, flipping the parity with probability $1/2$.
\end{itemize}
For an interval of genetic length $d$, partition $e^{Qd}$ into $\nu\times\nu$ blocks $A$ (parity preserved) and $B$ (parity flipped). By symmetry these blocks do not depend on the starting parity.

\begin{proposition}\label{prop:phase}
Let consecutive marker intervals each have genetic length $d$, and write $\one$ for the all-ones vector of length $\nu$. Then
\[
r=\tfrac1\nu\,\one^{\top}B\one,\qquad
p(k):=\PP(X_g=X_{g+k}=1)=\tfrac1\nu\,\one^{\top}B\,(A+B)^{k-1}B\,\one\qquad(k\ge1).
\]
\end{proposition}

\begin{proof}
For a stationary renewal process with $\nu$-phase Erlang inter-arrivals, the phase process is a stationary Markov chain whose stationary law is uniform on the $\nu$ phases. Augmenting it with the crossover parity gives the chain with generator $Q$, and the switch indicator of an interval is the parity increment over it. Summing out the parity of the intervening $k-1$ intervals gives the phase transition matrix $A+B$ for each of them. The formula then follows from the Markov property.
\end{proof}

\begin{lemma}[Gamma interference is weakly dependent]\label{lem:gamma-weak}
For fixed integer $\nu\ge1$ and fixed $\kappa$, there is a constant $C$ such that, for disjoint intervals $I_1,I_2$ within a bounded genetic distance, $\PP(X_{I_1}=X_{I_2}=1)\le C\,r_{I_1}r_{I_2}$.
\end{lemma}

\begin{proof}
Let $N_1,N_2$ be the crossover counts in $I_1,I_2$. Then $\PP(X_{I_1}=X_{I_2}=1)\le\EE N_1N_2\le C_1|I_1||I_2|$, because the second-order product density of a renewal process with $\mathrm{Gamma}(\nu,\nu\kappa)$, $\nu\ge1$, inter-arrivals is bounded on bounded ranges. Indeed, the $k$-fold convolution densities $(\nu\kappa)^{k\nu}t^{k\nu-1}e^{-\nu\kappa t}/\Gamma(k\nu)$ are bounded on bounded ranges and their sum converges there. Conversely, $r_I\ge\PP(\text{exactly one crossover in }I)\ge c|I|$ for $|I|$ bounded.
\end{proof}

By \cref{rem:weakdep}, the exact covering threshold of \cref{thm:threshold} holds verbatim in the Gamma model.

\subsection{Path probabilities for constructions}
Let $\bar F$ be the survival function of the inter-crossover distance on a gamete. For a segment of genetic length $L$, the probability that a gamete starts on a designated homolog and has no crossover in the segment is
\begin{equation}\label{eq:q0}
q_0(L)=\frac{\rho}{2}\int_L^\infty\bar F(x)\,dx,
\end{equation}
where $\rho$ is the crossover rate per unit length on a gamete. The probability that it starts on a designated homolog and has exactly one crossover, located in a window $[a,b]\subseteq[0,L]$, is
\begin{equation}\label{eq:q1}
q_1(L;a,b)=\frac{\rho}{2}\int_a^b\bar F(x)\,\bar F(L-x)\,dx.
\end{equation}
Both formulas hold for any stationary renewal crossover process on a gamete. The first crossover after the segment start has density $\rho\bar F(x)$; given that it occurs at $x$, no further crossover occurs before $L$ with probability $\bar F(L-x)$. The starting homolog contributes the factor $1/2$. The thinned Gamma chiasma process is such a renewal process, since independent thinning of a renewal process is again a renewal process. For example, if the gamete crossovers themselves have $\mathrm{Gamma}(2,2)$ spacings ($\rho=1$, $\bar F(x)=e^{-2x}(1+2x)$), then $q_0(L)=\tfrac12e^{-2L}(1+L)$ and $q_1(L;a,b)=\tfrac12e^{-2L}\int_a^b(1+2x)(1+2(L-x))\,dx$. These quantities replace $\tfrac12(1-r)^{m-1}$ and $\tfrac12r(1-r)^{m-2}$ when the explicit constructions of \cref{sec:generations,sec:unlimited} are run under interference.

\subsection{Certified finite-budget bounds}

\Cref{thm:A} gives, for each budget $B$, an explicit upper bound $\bar S(B)$ on the success probability. Since $\Sst$ is non-decreasing in $B$ (a strategy with budget $B$ is also admissible with any larger budget), the minimal budget $\Bst(0.95)$ is at least $B^\dagger$ whenever $\bar S(B^\dagger-1)<0.95$. We evaluated the bound in the benchmark geometry: one chromosome, $m$ equally spaced markers, two complementary homozygous founders, alternating target, so that $J$ consists of all $m-1$ gaps. The spacing $d$ is chosen so that the marginal rate is $r=1/m$ for every $\nu$.

\begin{table}[ht]
\centering
\caption{Minimal budgets $B^\dagger$ implied by \cref{thm:A} at $s=0.95$, $r=1/m$, under Gamma interference with shape $\nu$. Every entry is certified by interval arithmetic: $\bar S(B^\dagger-1)<0.95\le\bar S(B^\dagger)$. The last column is the non-directional bound of \cref{cor:junction}.}
\label{tab:cert}
\begin{tabular}{rrrrrrrrr}
\toprule
$m$ & $\nu=1$ & $2$ & $3$ & $4$ & $6$ & $8$ & $11$ & \cref{cor:junction}\\
\midrule
10 & 51 & 51 & 51 & 51 & 51 & 51 & 51 & 25\\
100 & 755 & 755 & 755 & 755 & 755 & 755 & 755 & 377\\
1{,}000 & 9{,}874 & 9{,}874 & 9{,}874 & 9{,}875 & 9{,}875 & 9{,}875 & 9{,}875 & 4{,}937\\
10{,}000 & 121{,}797 & 121{,}797 & 121{,}797 & 121{,}797 & 121{,}797 & 121{,}797 & 121{,}797 & 60{,}900\\
\bottomrule
\end{tabular}
\end{table}

The certification (\cref{app:cert}) evaluates $\bar S(B^\dagger-1)$ and $\bar S(B^\dagger)$ in $60$-digit decimal interval arithmetic with outward rounding. It uses only field operations: uniformisation with an explicit tail bound for $e^{Qd}$, Taylor series with remainder for $e^{-x}$, and repeated squaring for $a^{2B}$. The tightest certified margin is $0.95-\bar S(9874)\approx3.6\times10^{-7}$ at $m=1000$, $\nu=4$.

The ratio $\max_k p(k)/r^2$ reaches $1.39$ for $\nu=11$: strong interference makes interval pairs about one interference length apart more likely to switch together. Nevertheless the bounds hardly move, because $D_B$ is dominated by the many pairs of distant intervals, for which $p_{ij}\approx r_ir_j$.

\subsection{Two-pathway interference}
In many organisms, including maize, crossovers are better described as a superposition of an interfering pathway and a non-interfering pathway \cite{HousworthStahl2003}. Let a fraction $p$ of gamete crossovers come from an independent Poisson process and the rest from the Gamma model above, with chiasma rate $2(1-p)$ per Morgan. Write $r_G$ and $p_G(k)$ for the quantities of \cref{prop:phase} for the interfering pathway. Let $q$ be the probability of an odd number of Poisson crossovers in one interval. Since the Poisson parities are independent across disjoint intervals and independent of the Gamma pathway,
\[
r=r_G(1-q)+(1-r_G)q,\qquad
p(k)=p_G(k)(1-q)^2+2\big(r_G-p_G(k)\big)q(1-q)+\big(1-2r_G+p_G(k)\big)q^2.
\]
\Cref{lem:gamma-weak} extends to this superposition. With the spacing chosen so that $r=1/m$, we evaluated the minimal budgets implied by \cref{thm:A} in floating point, checking every $B$, for $\nu\in\{2,4,6,11\}$ and $p\in\{0,0.05,0.1,0.2,0.5\}$:
\begin{itemize}
\item every case gives $755$ for $m=100$;
\item every case gives $9874$ or $9875$ for $m=1000$;
\item every case gives $121{,}797$ for $m=10^4$.
\end{itemize}
At $p=0$ these values reproduce \cref{tab:cert} exactly. Increasing $p$ moves $\max_kp(k)/r^2$ towards $1$, for example from $1.386$ to $1.097$ at $\nu=11$. These values are not interval-certified.

\begin{remark}[Determinantal structure at $\nu=2$]\label{rem:dpp}
For $\nu=2$ the chiasma process is a determinantal point process with kernel $K(x,y)=\kappa e^{-2\kappa|x-y|}$; its correlation functions are the corresponding determinants, which determine the process because they obey Hadamard's bound. Determinantal processes with a locally trace-class positive contraction kernel are negatively associated \cite[Theorem~3.7]{Lyons2014}, so for $\nu=2$ the chiasma counts in disjoint intervals are negatively associated. We do not need this structure: \cref{thm:A} requires no form of negative dependence and covers every $\nu$, including shapes for which negative association is not available.
\end{remark}

%% file: sec_generations.tex
\section{Generations versus budget in the benchmark model}\label{sec:generations}

Throughout this section we work in the benchmark model: one chromosome, $m$ markers, two homozygous founders with constant complementary source strings, and an alternating target source string. We describe haplotypes by their \emph{source strings} in $\{0,1\}^m$, and write $D(h)$ for the number of \emph{breakpoints} of $h$, i.e.\ indices $i$ with $h_i\neq h_{i+1}$. The target has $D=m-1$. For an individual $x=(h,h')$ let $Q(x)=D(h)+D(h')$. We write $L=\log_2 m$, $\varphi=(1+\sqrt5)/2$, $\alpha=1/\log_2\varphi\approx1.4404$, and let $F_1=F_2=1$, $F_{t+1}=F_t+F_{t-1}$ denote the Fibonacci numbers.

\subsection{Breakpoint capacity}

\begin{lemma}\label{lem:capacity}
A gamete $H$ formed from a parent $(h^0,h^1)$ with switch vector $S$ satisfies
\[
D(H)\le D(h^0)+D(h^1)+K(S),
\]
where $K(S)$ is the number of switches. Hence an offspring $x'$ of parents $x_1,x_2$ whose two gametes have $K_1$ and $K_2$ switches satisfies $Q(x')\le Q(x_1)+Q(x_2)+K_1+K_2$.
\end{lemma}

\begin{proof}
If $H$ has a breakpoint at $i$ and the gamete does not switch at $i$, then the homolog it copies has a breakpoint at $i$.
\end{proof}

\begin{lemma}[Decomposition]\label{lem:decomp}
Let a parent have homologs whose breakpoint counts may be prescribed arbitrarily subject to $D\le U$ and $D\le V$ respectively (``capacities $U,V$''). Let $h$ be a source string with $D(h)=d$.
\begin{enumerate}
\item If $k\ge1$ is odd and $d\le U+V+k$, there are such homologs and a switch sequence with at most $k$ switches producing $h$.
\item If $k\ge2$ is even, $d\le U+V+k$, and $U$ or $V$ is even, the same conclusion holds.
\end{enumerate}
\end{lemma}

\begin{proof}
(1) If $d\le k$, take the two complementary constant strings as donors and switch at every breakpoint of $h$; this uses $d\le k$ switches. Otherwise split the $d-k$ remaining breakpoints into a prefix part with at most $U$ breakpoints and a suffix part with at most $V$, and make the middle $k$ consecutive breakpoints of $h$ switches. Donor $1$ equals $h$ on the prefix and is extended constantly to the right; donor $2$ equals $h$ on the suffix and is extended constantly to the left. Since $k$ is odd, the two constant extensions are complementary in the middle zone, so alternating between the donors at the $k$ middle breakpoints reproduces $h$.

(2) If $d<U+V+k$, apply (1) with $k-1$. If $d=U+V+k$, let $V$ be even. Donor $1$ supplies a prefix containing $U$ breakpoints; switch to donor $2$, which supplies the next stretch containing $V$ breakpoints; switch back to donor $1$; then make each of the remaining $k-2$ breakpoints a switch. Between leaving and re-entering, donor $1$ skips $V+2$ source changes of $h$, an even number, so it can be constant there. In the final alternating zone each donor skips exactly two changes between consecutive uses, so both donors can be constant there as well. The breakpoint budgets are exactly $U$ and $V$ and there are exactly $k$ switches.
\end{proof}

\subsection{The exact pedigree bottleneck}

A \emph{deterministic pedigree} of depth $T$ is a finite tree whose leaves are founders and whose internal nodes are offspring of generation at most $T$. Each internal node specifies its two parents and the source sequences of its two gametes, these produce the node's genotype, and the root is $(\tau,\tau)$. The \emph{cost} of a node is the total number of switches in its two gametes. Let $J_m(T)$ be the minimum, over all depth-$T$ pedigrees, of the maximum node cost.

\begin{theorem}[Exact bottleneck]\label{thm:JmT}
For $m\ge2$ and $T\ge2$,
\[
J_m(T)=\begin{cases}1,& m\le F_T,\\[2pt] \max\Big\{2,\Big\lceil\dfrac{2(m-1)}{2^{T-1}-1}\Big\rceil\Big\},& m>F_T.\end{cases}
\]
For $T\le1$ and $m\ge2$ the target is unreachable.
\end{theorem}

\begin{proof}
\emph{Node cost at most $K\ge2$.} Let $S_t$ be the largest possible value of $Q$ in generation $t$. Individuals of generation $1$ are offspring of homozygous founders, so $S_1=0$. \Cref{lem:capacity} gives $S_t\le2S_{t-1}+K$, hence $S_t\le(2^{t-1}-1)K$. Since $Q(\tau,\tau)=2(m-1)$, the target requires $2(m-1)\le(2^{T-1}-1)K$.

Conversely, let $u=\lfloor K/2\rfloor$ and $v=\lceil K/2\rceil$. We show by induction that every pair of source strings with breakpoint counts at most $(S_{t-1}+u,\ S_{t-1}+v)$, where $S_t:=(2^{t-1}-1)K$, can be produced in generation $t$ using node cost at most $K$. In generation $1$ any pair of constant strings is available. For generation $t$, each target homolog is produced by \cref{lem:decomp} from a parent of generation $t-1$, whose capacities are $S_{t-2}+u$ and $S_{t-2}+v$ with sum $S_{t-1}$. The parity hypotheses are met:
\begin{itemize}
\item if $K$ is odd, the two capacities differ by one, so one of them is even;
\item if $u=v$ is even, both capacities are even, because $S_{t-2}$ is a multiple of the even number $K$;
\item if $u=v$ is odd, part (1) of \cref{lem:decomp} applies directly.
\end{itemize}
The smaller capacity at generation $T$ is $\lfloor S_T/2\rfloor$, so $(\tau,\tau)$ is reachable if and only if $2(m-1)\le S_T$.

\emph{Node cost $1$.} Every node has one unswitched gamete. Let $A_t\ge B_t$ bound the sorted breakpoint counts of individuals of generation at most $t$, with $A_1=B_1=0$. The unswitched homolog is a copy and has at most $A_{t-1}$ breakpoints. The switched one has at most $A_{t-1}+B_{t-1}+1$, because its parent's two homologs together have at most $A_{t-1}+B_{t-1}$. Hence $A_t=A_{t-1}+B_{t-1}+1$ and $B_t=A_{t-1}$, and both recursions are attained by \cref{lem:decomp}(1) with $k=1$ and by intact transmission. Thus $A_t=F_{t+1}-1$ and $B_t=F_t-1$, and the target is reachable if and only if $m-1\le F_T-1$.

\emph{Node cost $0$} never creates breakpoints. Combining the three cases gives the formula.
\end{proof}

\begin{remark}
We checked the formula by exhaustive search over all reachable diploids and all $2^m$ source sequences for $m\le6$, $2\le T\le7$ and every $K\le2(m-1)$: all $210$ reachability decisions agree. For instance $J_{64}(6)=5$, $J_{64}(7)=J_{64}(10)=2$ and $J_{64}(11)=1$. With uniform rate $r<1/2$, the minimax log-probability cost of a pedigree node is exactly $J_m(T)\log\frac{1-r}{r}$ up to the additive term $-2(m-1)\log(1-r)+\log4$, which is common to all nodes.
\end{remark}

\subsection{Fixed number of generations}

\begin{theorem}[Fixed-$T$ law]\label{thm:fixedT}
For fixed $T\ge2$, $\lambda>0$ and $\delta\in(0,1)$,
\[
\lim_{m\to\infty}\frac{\log\Bst(T,\delta)}{m\log m}=\frac{2}{2^{T-1}-1}.
\]
\end{theorem}

\begin{proof}
\emph{Lower bound.} Let $k_m=\lceil2(m-1)/(2^{T-1}-1)\rceil$. By the proof of \cref{thm:JmT}, success within $T$ generations requires some offspring whose two gametes have at least $k_m$ switches in total. Each offspring has $K_1+K_2\sim\Bin(2(m-1),\lambda/m)$, so
\[
\PP(K_1+K_2\ge k_m)\le\binom{2(m-1)}{k_m}\Big(\frac\lambda m\Big)^{k_m}\le4^m\Big(\frac\lambda m\Big)^{k_m}.
\]
By \cref{lem:coupling} and the union bound, $1-\delta\le B\,4^m(\lambda/m)^{k_m}$, so $\log\Bst\ge k_m\log(m/\lambda)-O(m)$.

\emph{Upper bound.} Take an optimal pedigree from \cref{thm:JmT}, unfolded into a tree with at most $2^T-1$ internal nodes. A node with prescribed source sequences is produced by one birth with probability at least $p=\tfrac14(\lambda/m)^{J}(1-\lambda/m)^{2(m-1)}$, where $J=J_m(T)$. Breed the nodes in order of generation; spend $n=\lceil\ln(2^T/\delta)/p\rceil$ births on each, and keep the first success. The union bound gives overall failure probability at most $\delta$, and $\log B\le\log(2^Tn)=J\log(m/\lambda)+O(m)$. Since $J\le2(m-1)/(2^{T-1}-1)+2$, the theorem follows.
\end{proof}

\subsection{Logarithmically many generations}

\begin{theorem}[Budget exponent for $T=\lfloor cL\rfloor$]\label{thm:Phi}
For every fixed $c>1$ and $\delta\in(0,1)$,
\[
\Phi(c):=\lim_{m\to\infty}\frac{\log\Bst(\lfloor cL\rfloor,\delta)}{\log m}=\max\Big\{2,\ 3-\frac{3(c-1)}{\alpha-1}\Big\}.
\]
The two branches meet at $c=1+(\alpha-1)/3\approx1.1468$. Moreover:
\begin{enumerate}
\item If $B\le m^{b+o(1)}$ with $1\le b<2$, success with fixed positive probability requires $\liminf T/L^2\ge(2-b)^2/8$. In particular a budget $Cm(\log m)^A$ needs at least $(1/8-o(1))L^2$ generations.
\item For every integer sequence with $\lceil L\rceil+1\le T=L+o(L)$, the budget exponent equals $3$.
\end{enumerate}
\end{theorem}

The proof occupies the rest of this subsection. Throughout, $B\le m^{b+o(1)}$ for a fixed $b$, and we use the coupling of \cref{lem:coupling}.

\smallskip\noindent\emph{Switch counts.} The number of switches of a single gamete has exponential moment $\EE e^{K}\le e^{(e-1)\lambda}$. A union bound over the at most $2B$ pre-drawn gametes shows that, with probability $1-o(1)$, every gamete has at most $K_0:=C\log m$ switches. Below, counts are truncated: an event is counted only while all gametes so far satisfy this bound, which is known before the current gamete is drawn. Expectation bounds therefore require no conditioning on future events.

\smallskip\noindent\emph{Segments.} Fix $0<\gamma<1$, put $w=\lfloor m^\gamma\rfloor$, and divide the chromosome into $M=\lfloor m/w\rfloor$ disjoint \emph{segments} of $w$ markers. A gamete \emph{hits} a segment if it switches at a gap inside it; this has probability at most $\lambda w/m$.

\begin{lemma}[Square-logarithmic generations]\label{lem:sqlog}
Let $1\le b<2$ and $B\le m^{b+o(1)}$. Then success with probability bounded away from $0$ requires $T\ge(1-o(1))\tfrac{(2-b)^2}{8}L^2$.
\end{lemma}

\begin{proof}
Let $h=\lfloor uL\rfloor$. Call a segment \emph{bad} if, at some point of the breeding, either
\begin{itemize}
\item some gamete switches at least twice inside it, or
\item some gamete hits it while some gamete in the upstream pedigree of its parent, within the previous $h$ calendar generations, also hits it.
\end{itemize}
In the second condition we count every potential ancestral gamete, whether or not its switch is visible in the final genotype. The expected number of segments of the first kind is at most $2BM(\lambda w/m)^2$. For the second, the upstream pedigree within $h$ generations has at most $C2^h$ gamete nodes, each hitting at most $K_0$ segments. This leaves at most $C2^hK_0$ candidate segments, and the current gamete hits a given one with probability at most $\lambda w/m$. Dividing by $M\asymp m/w$, the expected fraction of bad segments is at most $C_\lambda B(w/m)^2(1+2^hK_0)$. This tends to $0$ whenever $b+2\gamma+u<2$. By Markov's inequality, with probability $1-o(1)$ a fraction $1-o(1)$ of segments is good.

Fix a good segment and trace the final target haplotype on it backwards. A traced sub-segment that is copied without a switch is followed into one parental homolog. A traced sub-segment with a switch has exactly one, by goodness, and splits into two sub-segments followed into the two homologs. Contracting unary steps yields a binary tree whose leaves are pieces copied from founders. A constant founder string agrees with the alternating target on at most one marker, so there are at least $w$ leaves. Some root-to-leaf path therefore contains at least $\lceil\log_2w\rceil$ effective switches. By goodness, consecutive ones are more than $h$ generations apart, so $T\ge(\lceil\log_2w\rceil-1)h\approx\gamma uL^2$. Maximising $\gamma u$ subject to $2\gamma+u<2-b$ gives $\gamma=(2-b)/4$ and $u\uparrow(2-b)/2$, hence the constant $(2-b)^2/8$.
\end{proof}

\Cref{lem:sqlog} shows in particular that $b\ge2$ for every fixed $c$, which gives the lower branch of $\Phi$.

\begin{lemma}[Local Fibonacci growth]\label{lem:fib}
Let $2\le b<3$, $B\le m^{b+o(1)}$, $0<\gamma<(3-b)/3$ and $h_0=4$. Call a segment \emph{exceptional} if some offspring satisfies both of the following:
\begin{enumerate}
\item both of its gametes hit the segment;
\item before these gametes were formed, some gamete in the upstream pedigree of either parent within the previous $h_0$ generations hit the segment. This includes the gametes that produced the parents' homologs.
\end{enumerate}
Then the expected fraction of exceptional segments is $o(1)$. Moreover, for a non-exceptional segment, the sorted breakpoint counts within the segment of any individual of generation at most $t$ are bounded by
\[
A_t=K_0(2\varphi^{t+1}-1),\qquad D_t=K_0(2\varphi^{t}-1).
\]
\end{lemma}

\begin{proof}
Given the history, condition (2) proposes at most $CK_0$ candidate segments. The two new gametes are drawn independently, even under selfing, so each candidate satisfies (1) with probability at most $(\lambda w/m)^2$. The expected fraction is therefore $O(BK_0(w/m)^3)=o(1)$.

For the bounds, use induction on $t$; the case of founders is trivial. Suppose at least one gamete of the new individual does not hit the segment. That homolog is a copy and has at most $A_{t-1}=D_t$ breakpoints in the segment. The other has at most $A_{t-1}+D_{t-1}+K_0=A_t$ by \cref{lem:capacity}, since $\varphi^t+\varphi^{t-1}=\varphi^{t+1}$. If both gametes hit the segment, non-exceptionality implies that no relevant upstream gamete hit it within the previous four generations. So the four parental homologs restricted to the segment are copies of haplotypes of generation at most $t-5$, or of founders. For $t\ge5$ each new homolog therefore has at most $2A_{t-5}+K_0\le D_t$ breakpoints, using $4\varphi^{t-4}\le2\varphi^{t}$, i.e.\ $2\le\varphi^4$. For $t\le4$ the upstream gametes up to the founders never hit the segment, and each homolog has at most $K_0$ breakpoints. Repeated ancestors and skipped generations only reduce the counts.
\end{proof}

A complete target segment has $w-1$ breakpoints. By \cref{lem:fib}, the first generation in which a non-exceptional segment appears complete on some haplotype is at least $\log_\varphi(w/K_0)-O(1)=\alpha\log_2w-O(\log\log m)$.

\begin{proof}[Proof of the lower bound in \cref{thm:Phi}]
Let $2\le b<3$ and $\gamma<(3-b)/3$, and let $d=\lfloor(1-\gamma)L-3\log_2L\rfloor$. Consider the last $d$ generations of the pedigree of a candidate target haplotype. They contain at most $2^d-1$ gamete nodes, each hitting at most $K_0$ segments, so at most $K_02^d=o(M)$ segments are touched. Since a fraction $1-o(1)$ of segments is non-exceptional with probability $1-o(1)$, some non-exceptional segment is copied intact through the last $d$ generations from a haplotype of generation at most $T-d$. If $T<d$, cut the pedigree at the founders instead, which already excludes success. Hence success with probability bounded away from zero requires
\[
T\ge d+\alpha\log_2 w-O(\log\log m)=[1+(\alpha-1)\gamma]L-O(\log\log m).
\]
Letting $\gamma\uparrow(3-b)/3$, any $T=\lfloor cL\rfloor$ forces $c\ge1+(\alpha-1)(3-b)/3$, i.e.\ $b\ge3-3(c-1)/(\alpha-1)$. Together with \cref{lem:sqlog}, applied along any subsequence of budget exponents, this gives $\liminf\log\Bst/\log m\ge\max\{2,3-3(c-1)/(\alpha-1)\}$. The same argument at $T=L+o(L)$ excludes every $b<3$, which is the lower bound in part (2).
\end{proof}

\begin{proof}[Proof of the upper bound in \cref{thm:Phi}]
Fix $0<\gamma<1$ and $s=\lfloor m^\gamma\rfloor$. Partition the chromosome into $N=\Theta(m/s)$ consecutive \emph{cores} of length between $s$ and $2s$, and extend each core by $\lfloor s/4\rfloor$ markers on each side, truncated at the chromosome ends. Adjacent extended cores then share $\Theta(s)$ target markers.

\emph{Early phase.} In parallel, assemble the target on each extended core using node cost at most $1$ (one designated switch per offspring). Call an individual of \emph{type A} if it can transmit the whole extended core with at most one designated switch, and of \emph{type B} if one of its homologs already carries the whole extended core. Capacities start at $(1,1)$ and evolve as $(A,B)\mapsto(A+B,A)$:
\begin{itemize}
\item a new A is formed from gametes sent by an A and a B;
\item a new B is formed by an A sending the whole piece, paired with any parent.
\end{itemize}
Leaf groups may be shortened to the available capacity, so no waiting or padding is needed. Each extended core reaches type B within $\alpha\log_2s+O(1)$ generations. Unfolded, the procedure is a tree with $O(s)$ tasks per extended core, because binary nodes partition disjoint leaf groups and unary B-from-A nodes are never consecutive. A task asks for one gamete with exactly one switch at a prescribed gap and one gamete with none (or two gametes with none), which has probability $\Theta(1/m)$. Hence each task costs $O(m)$ expected births, and the early phase costs $O(m^2)$ in total.

\emph{Late phase.} Merge the $N$ extended cores along a balanced binary tree. Each tree node keeps a type-A parent for its union; at the leaves, the type-B individuals of the early phase serve. To merge two siblings, their type-A parents each produce a gamete carrying their union; the two gametes form one new individual. The two unions overlap in $\Theta(s)$ target markers, so the new individual transmits the merged union with one switch anywhere in the overlap and no other switch. Such a designated gamete has probability at least $c_\lambda s/m$, since each admissible cut has path probability $\tfrac12r(1-r)^{m-2}$. Hence one birth succeeds with probability at least $c'_\lambda(s/m)^2$, and the $O(m/s)$ internal nodes cost $O((m/s)^3)$ expected births. The tree has height $\log_2(m/s)+O(1)$, and a final selfing at the root costs one more generation and $O((m/s)^2)$ expected births.

Adding the phases, $T\le[1+(\alpha-1)\gamma]L+O(1)$ with expected cost $O(m^2+m^{3(1-\gamma)})$. Markov's inequality converts the expectation into a hard budget for success probability $1-\delta$. For $T=\lfloor cL\rfloor$, choose $\gamma<\min\{1/3,(c-1)/(\alpha-1)\}$ and let it increase to this value; this gives the upper bound.
\end{proof}

\begin{proof}[Proof of the upper bound in part (2)]
In generation $1$ any pair of constant strings is available. If each homolog can carry up to $U$ breakpoints, \cref{lem:decomp}(1) with $k=1$ produces any string with at most $2U+1$ breakpoints by one designated switch per gamete. Thus $U_t=2^{t-1}-1$, and both homologs of the target are produced at generation $t=\lceil L\rceil+1$. The pedigree has $O(m)$ nodes, each succeeding with probability $\Theta(m^{-2})$ per birth, so the total budget is $O(m^3)$.
\end{proof}

\subsection{The integer endpoint has no budget exponent}

Let $T=\lfloor\log_2m\rfloor$, $\rho_m=m/2^T\in[1,2)$, and $e(m)=\ln\Bst(T,\delta)/\ln m$.

\begin{theorem}\label{thm:endpoint}
Along every subsequence with $\rho_m\to\rho$, $\liminf e(m)\ge4\rho$. Moreover, $\limsup_{t\to\infty}e(2^t)\le5$, and $e(m)\le9+o(1)$ for all $m$. Hence $\liminf_m e(m)\le5<8\le\limsup_m e(m)$, and $\lim_m e(m)$ does not exist.
\end{theorem}

\begin{proof}
\emph{Lower bound.} Use the coupling of \cref{lem:coupling}. With probability $1-o(1)$, every gamete has at most $K_0=C\log m$ switches. A haplotype of generation at most $h$ ($h\ge2$) is influenced by at most
\[
P=1+\sum_{j=0}^{h-3}2^j=2^{h-2}
\]
births: its own birth, the birth of the parent that sent it, the births of that parent's two parents, and so on down to generation $2$. Generation-$1$ homologs are constant and need no births.

Every breakpoint of the haplotype lies at a switch of one of the $2P$ gametes of these births. An alternating three-marker window requires breakpoints at two adjacent gaps.

Take $h=\lceil3\log_2\log_2m\rceil$. Fix any set of $P$ births and let $\mathcal S$ be the union of the switch positions of its $2P$ gametes. Gaps belong to $\mathcal S$ independently, each with probability at most $2P\lambda/m$. If $\mathcal S$ contains $k$ pairs of adjacent gaps, choose $k$ of them. They form $c$ runs of adjacent gaps using exactly $k+c$ distinct gaps; there are at most $2^k$ run-length compositions and at most $m^c$ choices of run starting positions. Hence, for $k=O(P)$,
\[
\PP(\mathcal S\text{ has }\ge k\text{ adjacent pairs})\le\sum_{c=1}^k2^km^c\Big(\frac{2\lambda P}{m}\Big)^{k+c}\le m^{-k}e^{O(k\log(2P))}.
\]
There are at most $B^P$ sets of $P$ births, so with $k=\lceil(b+\varepsilon)P\rceil$ a union bound shows that, with probability $1-o(1)$, \emph{every} set of $P$ births creates fewer than $k$ adjacent pairs. This covers all pedigrees chosen adaptively.

Now trace a candidate target haplotype back to generation $h$, and let $d=T-h$. There are at most $2^d$ haplotypes at the cut and at most $2^d-1$ gamete nodes after it. Each of the $m-2$ alternating windows either lies intact on one cut haplotype, or contains a switch of a later gamete. A single switch lies in at most two windows. Hence success forces
\[
m-2\le2^dk+2K_0(2^d-1).
\]
Since $k=(b+\varepsilon)2^{h-2}$ and $K_0/2^h\to0$, dividing by $2^T$ gives $\rho\le(b+\varepsilon)/4$, i.e.\ $b\ge4\rho$.

\emph{Upper bounds.} Fix an odd number $u$ and a parent whose homolog capacities are $a$ and $a'$. By \cref{lem:decomp}(1), every string with at most $a+a'+u$ breakpoints can be produced with $u$ switches.

For $e=5$, produce in generation $2$, by selfing one $F_1$, the $O(m)$ prescribed leaf homolog pairs with $2$ and $3$ switches. Each pair has probability $\Theta(m^{-5})$ per birth, so collecting all of them takes $O(m^5\log m)$ births. Thereafter every node uses $(u,v)=(1,3)$ switches. The capacity sum satisfies $S_2=5$ and $S_t=2S_{t-1}+4$, so $S_t=9\cdot2^{t-2}-4$, and the smaller capacity at generation $T$ is $9\cdot2^{T-3}-3$. This is at least $2^T-1=m-1$ when $m=2^T$ and $T\ge4$. The remaining $O(m)$ nodes each cost $O(m^4)$ expected births, so $e(2^T)\le5+o(1)$.

For $e=9$, start from capacities $(4,5)$ and use $(u,v)=(3,5)$. Then $S_t=17\cdot2^{t-2}-8$, and the smaller capacity at generation $T$ is $17\cdot2^{T-3}-5\ge2^{T+1}-2$ for $T\ge5$. This covers every $m<2^{T+1}$ at cost $O(m^9\log m)$.

Finally, along $m=2^{t+1}-1$ we have $\rho_m\to2$, and the lower bound gives $\liminf e\ge8$.
\end{proof}

\begin{remark}
A finer encoding argument appears to improve the lower bound to $4\rho+\tfrac12$, which would locate the oscillation in $[4.5,5]$ and $[8.5,9]$. We have not verified that argument line by line, and do not use it.
\end{remark}

\subsection{Non-asymptotic generation--population bounds}\label{sec:P4}

We return to arbitrary founders, $C$ chromosomes and independent intervals. Generation $t$ produces at most $N_t$ offspring, $t=1,\dots,T$.

\begin{proposition}[Upper bound on success]\label{prop:P4upper}
Fix a threshold $u>0$. For chromosome $c$, let $s_c(u)$ be the minimum number of founder pieces covering $\tau$ on $c$, when pieces may be joined only at gaps with $r_g\ge u$. Fix integers $k_{c,t}\ge0$, and let
\[
a_{c,t}=\prod_{g\in c:\,r_g<u}(1-r_g)\cdot\sum_{d=0}^{k_{c,t}}[z^d]\prod_{g\in c:\,r_g\ge u}\big((1-r_g)+r_gz\big)
\]
be the probability that a gamete has no switch at gaps with $r_g<u$ and at most $k_{c,t}$ switches on $c$. Let $\mathcal C_*$ be the set of chromosomes with $s_c(u)>1+\sum_{t=1}^T2^{T-t}k_{c,t}$. Then
\[
\Sst(T;N_1,\dots,N_T)\le\prod_{c\in\mathcal C_*}\Big[1-\prod_{t=1}^Ta_{c,t}^{2N_t}\Big].
\]
\end{proposition}

\begin{proof}
On the event that every generation-$t$ gamete obeys the restriction on chromosome $c$, the number of founder-source boundaries on $c$ of any generation-$t$ haplotype satisfies $D_{c,t}\le2D_{c,t-1}+k_{c,t}$, by the argument of \cref{lem:capacity}. All boundaries lie at gaps with $r_g\ge u$, so a generation-$T$ haplotype is a union of at most $1+\sum_t2^{T-t}k_{c,t}$ founder pieces joined at such gaps. For $c\in\mathcal C_*$ this is too few to produce $\tau$ on $c$. The restriction events are determined by the switch array, have probabilities $\prod_ta_{c,t}^{2N_t}$, and are independent across chromosomes.
\end{proof}

\begin{proposition}[Achievable success]\label{prop:P4lower}
For a set $I$ of consecutive markers and a gap $j\in I^\circ$, let $Q(I)=\tfrac12\prod_{g\in I^\circ}(1-r_g)$ and $Q(I,j)=Q(I)\,r_j/(1-r_j)$. Organise a minimum $u$-restricted founder cover of each chromosome as a balanced binary tree, merge the chromosomes along a balanced binary tree, and self at the end. This takes
\[
T_0=\max_c\lceil\log_2s_c(u)\rceil+\lceil\log_2C\rceil+2
\]
generations. Let $\mathcal V$ be the resulting set of tasks. Each task $v$ has a per-birth success probability $p_v$, computable from the $Q$'s as a product of the transmission probabilities of its two parents. If $n_v$ births are allocated to task $v$, with $\sum_{v\in\mathcal V_t}n_v\le N_t$ in every generation, then for $T\ge T_0$
\[
\Sst(T;N_1,\dots,N_T)\ge\prod_{v\in\mathcal V}\big[1-(1-p_v)^{n_v}\big].
\]
In particular, $n_v=\lceil\ln\delta_v/\ln(1-p_v)\rceil$ with $\sum_v\delta_v\le\delta$ guarantees success probability at least $1-\delta$.
\end{proposition}

\begin{proof}
Each internal node of a chromosome tree keeps a bridge parent whose two homologs carry the left and right target pieces completely. Its parent node needs one designated switch at a gap $j$ of the cover, with path probability $Q(I,j)$, while leaves are transmitted intact with probability $Q(I)$. Conditionally on the success of all preceding tasks, task $v$ succeeds at least once in $n_v$ births with probability at least $1-(1-p_v)^{n_v}$. The bound follows by the chain rule.
\end{proof}

%% file: sec_unlimited.tex
\section{Unlimited generations: near-linear budgets}\label{sec:unlimited}

With no limit on generations, \cref{thm:threshold} gives the lower bound $\Bst(s)\ge(m/\lambda)[\ln m-\ln(-\ln s)-o(1)]$ in the benchmark model. This section proves a near-linear upper bound.

\begin{theorem}\label{thm:unlimited}
In the benchmark model, for every $s\in(0,1)$ there is $C=C_{\lambda,s}$ such that
\[
\Bst(s)\le C\,m\,(1+\ln m)^{3/2}\exp\Big(\sqrt{2\ln2\,\ln m}\Big).
\]
\end{theorem}

\subsection{Reduction to random single-switch splicing}
Consider the following abstract operation on a collection of haplotypes over $n$ positions: choose two stored haplotypes $(x,y)$, draw a cut uniformly among the $n-1$ gaps, and add the prefix of $x$ followed by the suffix of $y$ to the collection. Nothing is ever deleted.

\begin{lemma}\label{lem:singleswitch}
In the benchmark model one such operation can be simulated with $O_\lambda(1)$ expected births.
\end{lemma}

\begin{proof}
Put the two stored haplotypes into one diploid. Each parent transmits the required homolog intact with probability $\tfrac12(1-\lambda/m)^{m-1}\ge c_\lambda$, so this costs $O(1)$ expected births. From that diploid, a gamete that starts on $x$ and switches exactly once has probability $(m-1)\tfrac12(\lambda/m)(1-\lambda/m)^{m-2}\ge c'_\lambda$. Given this event, the cut is uniform. Every failed offspring is charged.
\end{proof}

An \emph{ordered splicing task} of size $n$ gives, for each position, a requirement together with at least one stored haplotype meeting it there. The goal is a haplotype meeting every requirement. Let $F(n)$ be the worst-case expected number of operations used by the construction below. Initially every target position is carried by a founder.

\subsection{Grouped binary splicing}
Let $n$ be a power of $2$ and $r\le n/2$ a power of $2$. Starting from single positions, merge adjacent blocks of equal length in rounds. In the round with half-block length $\ell=2^j$ there are $N=n/(2\ell)$ mother blocks. Put $g_\ell=\max(1,r/\ell)$ and $q_\ell=N/g_\ell$, and partition the mother blocks into $g_\ell$ groups by index modulo $g_\ell$.

For each group, build two templates: one carrying all $q_\ell$ left half-blocks, and one carrying all $q_\ell$ right half-blocks. Consecutive left half-blocks of a group are separated by exactly $d=(2g_\ell-1)\ell+1$ admissible cuts, i.e.\ cuts that do not split any half-block of the group. Building a template is an ordered splicing task of size $q_\ell$ on virtual positions, namely the half-blocks.

A uniform cut is admissible with probability
\[
\alpha_\ell=\frac{(q_\ell-1)d}{n-1}\ge\Big(1-\frac1{q_\ell}\Big)\Big(1-\frac1{2g_\ell}\Big)\ge\frac14,
\]
and, conditionally on admissibility, the virtual gap it falls in is uniform. Each virtual operation therefore costs $1/\alpha_\ell$ real operations in expectation, and the two templates cost at most $2F(q_\ell)/\alpha_\ell$. If $q_\ell=1$, the existing carriers are reused.

Once a group's two templates exist, repeatedly splice the left template with the right template. A cut at the central gap of mother block $i$ produces a haplotype carrying the whole of block $i$. Each specific central cut has probability $1/(n-1)$, so collecting all $q_\ell$ of them costs $(n-1)H_{q_\ell}$ in expectation, where $H_q$ is the $q$-th harmonic number.

\subsection{Proof of \texorpdfstring{\cref{thm:unlimited}}{Theorem}}
Let $t=\ln n$ and $c_0=\sqrt{2\ln2}$, and let $r$ be the largest power of $2$ with $r\le e^{c_0\sqrt t}$. Then $q_\ell=q_*:=n/(2r)$ for $\ell\le r$, and $q_\ell=n/(2\ell)\le q_*$ for $\ell>r$. Since $\sum_\ell g_\ell\le2r+\log_2n$, the collection costs total at most $Cnr(1+t)$.

Let $f(t)=(1+t)^{3/2}e^{c_0\sqrt t}$ and suppose $F(q)\le Kqf(\ln q)$ for all $q<n$. Using $2g_\ell q_\ell=n/\ell$, the template costs total at most
\[
Kn\sum_\ell\frac{f(\ln q_\ell)}{\ell\,\alpha_\ell}\le Kn\big(2+O(r^{-1/2}+q_*^{-1})\big)f(\ln q_*).
\]
In the rounds with $\ell\le\sqrt r$ we have $g_\ell\ge\sqrt r$, so $1/\alpha_\ell\le1+O(r^{-1/2}+q_*^{-1})$, and $\sum_{\ell=1,2,4,\dots}1/\ell=2$. In the remaining rounds, $1/\alpha_\ell\le4$ and $\sum_{\ell>\sqrt r}1/\ell=O(r^{-1/2})$.

Write $u=\ln(2r)$, so that $u>c_0\sqrt t$ and $\ln q_*=t-u$. Concavity of the square root gives
\[
c_0\big(\sqrt{t-u}-\sqrt t\big)\le-\frac{c_0u}{2\sqrt t}\le-\ln2.
\]
The polynomial factor contributes $\big((1+t-u)/(1+t)\big)^{3/2}\le1-c/\sqrt t$, which dominates the error terms $O(r^{-1/2}+q_*^{-1})$ since these decay like $e^{-c\sqrt t}$. Hence
\[
\big(2+O(r^{-1/2}+q_*^{-1})\big)\frac{f(t-u)}{f(t)}\le1-\frac{b}{\sqrt t}
\]
for some $b>0$ and all large $t$. Moreover $r(1+t)\le f(t)(1+t)^{-1/2}$. For $K$ large, the slack $bKnf(t)/\sqrt t$ pays for the collection costs, so $F(n)\le Knf(\ln n)$. Enlarging $K$ covers the finitely many small $n$, which can be handled by direct splicing.

For general $m$, let $n$ be the largest power of $2$ not exceeding $m$. Run the construction on the first $n$ and on the last $n$ markers; a uniform cut falls in the projected range with probability bounded below. Then join the two halves with one more splice, which costs $O(m)$ in expectation, and self the carrier to homozygosity, which costs $O(1)$ in expectation. By \cref{lem:singleswitch} the total expected number of births is $O(mf(\ln m))$. Stopping when a budget of $(1-s)^{-1}$ times this expectation is exhausted gives success probability at least $s$ by Markov's inequality.\qed

\begin{problem}\label{prob:H}
In the benchmark model with unlimited generations, do there exist constants $C,A$, independent of $m$, such that $\Bst(s)\le Cm(1+\ln m)^A$ for all large $m$? Equivalently, can the factor $\exp(\sqrt{2\ln2\,\ln m})$ be replaced by a fixed power of $\ln m$? The present bounds,
\[
\frac{m}{\lambda}\big[\ln m-\ln(-\ln s)-o(1)\big]\ \le\ \Bst(s)\ \le\ C\,m(1+\ln m)^{3/2}e^{\sqrt{2\ln2\,\ln m}},
\]
leave both answers possible. By \cref{lem:sqlog}, any such polylogarithmic-budget strategy must use at least $(1/8-o(1))(\log_2m)^2$ generations.
\end{problem}

%% file: sec_stacking.tex
\section{Several chromosomes: minimal generations and the cost of stacking}\label{sec:stacking}

\Cref{sec:generations} treats one chromosome. With $C$ chromosomes a second resource conflict appears. A strategy that is short of generations must transmit many finished target chromosomes intact \emph{in the same gamete}, and a heterozygous chromosome is transmitted intact with probability at most of order $q_c=\tfrac12\prod_{g\in G_c}(1-r_g)$. This is the multi-locus analogue of classical gene pyramiding \cite{Servin2004}, with the loci replaced by whole chromosomes. This section makes it precise. We use the independent model throughout.

For $0<s<1$ and $0\le p\le 1$ put
\[
H_s(p)=\frac{\ln(1-s)}{\ln(1-p)}\qquad(0<p<1),\qquad H_s(0)=+\infty,\quad H_s(1)=0 .
\]

\begin{lemma}[Per-birth events]\label{lem:perbirth}
Suppose that success forces some birth to realise an event $E$, and that, conditionally on the whole history up to the choice of its parents, every birth realises $E$ with probability at most $p$. Then $\Sst(B,T)\le1-(1-p)^B\le Bp$, so $\Bst(T,s)\ge\lceil H_s(p)\rceil$ and $\Bst(T,s)\ge s/p$.
\end{lemma}

\begin{proof}
Pad a stopped strategy with births that never realise $E$. Conditionally on no occurrence among the first $b-1$ births, the $b$-th birth avoids $E$ with probability at least $1-p$, by (M3). Induction on $b$ gives $\PP(\text{no occurrence in }B\text{ births})\ge(1-p)^B$.
\end{proof}

\subsection{The minimal number of generations in the general model}

Cut every chromosome at all gaps with $r_g>0$. Inside a resulting \emph{block} all gaps have $r_g=0$, so every gamete copies a block from a single parental homolog. For a founder $f$ let $A_f$ be the set of blocks on which at least one homolog of $f$ agrees with $\tau$. A set $F'$ of founders \emph{covers} chromosome $c$ if every block of $c$ lies in $\bigcup_{f\in F'}A_f$. Let $K$ be the minimum size of a founder set covering all chromosomes, with $K=\infty$ if some block lies in no $A_f$.

\begin{proposition}[Minimal generations]\label{prop:Tmin}
If $K=\infty$, the target cannot be produced. If some founder is $(\tau,\tau)$, then $T_{\min}=0$. Otherwise, the smallest $T$ with $\Sst(B,T)>0$ for some finite $B$ is
\[
T_{\min}=1+\lceil\log_2K\rceil,
\]
and for every $T\ge T_{\min}$ and $s<1$ the budget $\Bst(T,s)$ is finite.
\end{proposition}

\begin{proof}
\emph{Ancestry.} Call a haplotype of a generation-$t$ individual ($t\ge1$) a generation-$t$ haplotype. It is a gamete of a parent of generation at most $t-1$. By induction on $t$, each of its blocks is a copy of the same block of some founder homolog, and the founders involved number at most $2^{t-1}$. For $t=1$ the parent is a founder. For $t\ge2$, the parent's two homologs are haplotypes of generation at most $t-1$, or founder homologs.

\emph{Lower bound.} If $(\tau,\tau)$ has generation $T$, then $\tau$ is a generation-$T$ haplotype. Its blocks are copied from at most $2^{T-1}$ founders, and these founders cover all chromosomes. Hence $K\le2^{T-1}$.

\emph{Construction.} We claim that for every set $F'$ of $k\ge1$ founders some individual of generation at most $\lceil\log_2k\rceil$ can be produced with positive probability and emits, with positive probability, a gamete that agrees with $\tau$ on every block of $\bigcup_{f\in F'}A_f$.
\begin{itemize}
\item For $k=1$, take the founder itself. Consecutive blocks are separated by gaps with $r_g>0$, so every prescribed sequence of homolog choices per block has positive probability.
\item For $k\ge2$, split $F'$ into halves of sizes $\lceil k/2\rceil$ and $\lfloor k/2\rfloor$ and apply the claim to each. Cross the two individuals and require each to emit its prescribed gamete. The offspring has generation at most $\lceil\log_2k\rceil$, and its two homologs together agree with $\tau$ on all blocks of the union, so it emits the required gamete with positive probability.
\end{itemize}
Applying the claim to a cover of size $K$ and selfing the resulting individual, with both gametes prescribed to be $\tau$, gives $(\tau,\tau)$ in generation $1+\lceil\log_2K\rceil$ with positive probability. Each of the finitely many steps has a positive per-birth success probability given its parents. Repeating a step with the same parents does not increase the generation, so allocating $\lceil H_{s'}(p_v)\rceil$ births to step $v$ with $\prod_v s'_v\ge s$ gives success probability at least $s$ with finite budget.
\end{proof}

\subsection{A generation-dependent bound in the general model}

For an individual $x$ and a chromosome $c$, let $n_c(x)\in\{0,1,2\}$ be the number of homologs of $x$ that agree with $\tau$ on all of chromosome $c$. Put
\[
D(x)=\sum_{c=1}^C\big(2-n_c(x)\big),
\]
the number of \emph{missing whole target chromosomes}. For $t\ge1$ let $K_t$ be the largest number of chromosomes covered by a set of at most $2^{t-1}$ founders, and put $D_t=2(C-K_t)$. Put $D_0=\min_fD(f)$. By the ancestry argument above, every individual of generation at most $t$ satisfies $D(x)\ge D_t$, and $D_t$ is non-increasing in $t$. Let
\[
\beta=\min_c\frac{3+\prod_{g\in G_c}(1-2r_g)}{4}\in\big[\tfrac34,1\big],
\qquad
\kappa(\gamma)=\beta-\gamma+\gamma\ln(\gamma/\beta)\quad(0<\gamma<\beta).
\]

\begin{proposition}\label{prop:Dbound}
In the independent model, for every $0<\gamma<\beta$, every $T\ge1$ and every strategy,
\[
\Sst(B,T)\le1-(1-p_T)^B,\qquad
p_T=\exp\Big(-\kappa(\gamma)\max_{0\le t<T}D_t\,\gamma^{T-t-1}\Big).
\]
\end{proposition}

\begin{proof}
\emph{One gamete.} Fix a parent $x$ and a chromosome $c$.
\begin{itemize}
\item If $n_c(x)=1$, the other homolog differs from $\tau$ at some marker. By (M1) the gamete copies the target homolog there with probability exactly $\tfrac12$.
\item If $n_c(x)=0$, either some marker has both homologs different from $\tau$, and then the gamete cannot be $\tau$ on $c$. Or there are markers $i\neq j$ at which the gamete must copy different homologs. The source at $i$ is a fair coin independent of the parity of the switches between $i$ and $j$, and this parity is odd with probability $\tfrac12(1-\prod(1-2r_g))\le\tfrac12(1-\prod_{g\in G_c}(1-2r_g))$, the product being over the gaps between $i$ and $j$.
\end{itemize}
Hence the gamete fails to be $\tau$ on $c$ with probability at least $\beta(2-n_c(x))/2$, in all three cases.

\emph{One birth.} Given parents $x,y$, $D(z)$ is a sum of $2C$ independent indicators with total mean $\mu\ge\beta(D(x)+D(y))/2$. If $D(x),D(y)\ge a$ and $\lambda=\ln(\beta/\gamma)$, then
\[
\PP(D(z)<\gamma a\mid x,y)\le e^{\lambda\gamma a}\,\EE[e^{-\lambda D(z)}\mid x,y]\le\exp\big(\lambda\gamma a-\mu(1-e^{-\lambda})\big)\le e^{-\kappa(\gamma)a}.
\]

\emph{Thresholds.} Fix $t<T$ with $D_t>0$, and set $\theta_g=D_t$ for $g\le t$ and $\theta_g=D_t\gamma^{g-t}$ for $g>t$. Individuals of generation at most $t$ satisfy $D\ge\theta_g$. The successful individual has $D=0<\theta_g$. Hence some birth produces an offspring $z$ of generation $g\in(t,T]$ that violates $\theta_g$ while both parents satisfy their thresholds, which are at least $\theta_{g-1}=D_t\gamma^{g-t-1}$. By the previous step, this has conditional probability at most $\exp(-\kappa(\gamma)D_t\gamma^{T-t-1})$. Apply \cref{lem:perbirth} and optimise over $t$.
\end{proof}

\begin{remark}
If $D_t\ge aC$ for some fixed $a>0$ while only a bounded number $T-t$ of generations remain, then $\log\Bst(T,s)=\Omega(C)$. However, $D_t=0$ for every $t\ge T_{\min}-1$, so the bound decays geometrically in $T-T_{\min}$, and as $T\to\infty$ only \cref{thm:fragment} remains. With many diverse founders $K$ is small, and \cref{prop:Dbound} is informative only within one or two generations of $T_{\min}$. The sharper phenomenon of \cref{thm:stackTheta} below concerns the stacking of whole chromosomes, which this bound does not resolve.
\end{remark}

\subsection{The stacking model}

To isolate the cost of combining finished chromosomes, consider the following abstraction.
\begin{itemize}
\item An individual is described by the numbers $n_c\in\{0,1,2\}$ of target copies of chromosome $c$.
\item A gamete carries the target copy of $c$ with probability $1$, $q_c$ or $0$ according as $n_c=2,1,0$, independently over chromosomes and gametes, where $0<q_c\le\tfrac12$.
\item Founder $F_c$ has $n_c=2$ and $n_{c'}=0$ for $c'\ne c$.
\item Success means $n_c=2$ for all $c$.
\item Generations and births are as in \cref{sec:model}, and $C\ge2$.
\end{itemize}
In this model every target copy descends from a unique founder. Write $V(x)=\sum_cn_c(x)$.

The model is an abstraction. In the general model, recombination may also rebuild a target chromosome from partial copies. Its \emph{constructions} transfer, however: if a line homozygous for $\tau_c$ is available for every $c$, then a parent with one copy of $\tau_c$ transmits it with probability at least $q_c$ (start on the target homolog, no switch), whatever the other homolog. By \cref{lem:panel}(2), every stacking schedule below is therefore an upper bound in the general model, once its donor lines are counted.

\begin{proposition}\label{prop:stackmin}
In the stacking model, $T_{\min}=\lceil\log_2C\rceil+1$ and $\Bst(T,s)\ge C$ for every $T$.
\end{proposition}

\begin{proof}
A generation-$t$ haplotype ($t\ge1$) descends from at most $2^{t-1}$ founders. Each founder contributes target copies of one chromosome only. Hence
\[
V(x)\le U_t:=2\min\big(C,2^{\max(t-1,0)}\big)
\]
for every $x$ of generation at most $t$, and $V=2C$ needs $2^{T-1}\ge C$, i.e.\ $T\ge\lceil\log_2C\rceil+1$. A balanced binary tree on the founders, with each parent required to transmit all its target chromosomes, followed by one selfing, attains this, as in \cref{prop:Tmin}.

Both parents of a successful birth transmit all $C$ target chromosomes, so each has all $C$ founders in its ancestry. A pedigree whose ancestry contains $C$ founders contains at least $C-1$ births, since each birth at most merges two ancestry sets. Adding the successful birth gives $C$.
\end{proof}

\begin{theorem}[Capacity bounds for stacking]\label{thm:stackLB}
In the stacking model let $T\ge T_{\min}$ and $q_{\max}=\max_cq_c$.
\begin{enumerate}
\item Put
\[
k_T=\max_{0\le t<T}\Big\lceil\frac{2C-U_t}{T-t}\Big\rceil,\qquad
\rho_T=\max_{0\le n\le2C}\PP\big(\Bin(n,q_{\max})\ge k_T+\lceil n/2\rceil\big).
\]
Then $\Bst(T,s)\ge\max\{C,\lceil H_s(\rho_T)\rceil\}$.
\item Put $w_c=2\ln\big((1-q_c)/q_c\big)$ and $W=\sum_cw_c$. Let $U^{(w)}_t$ be twice the sum of the $\min(C,2^{\max(t-1,0)})$ largest $w_c$, and let
\[
d_T=\max_{0\le t<T}\frac{2W-U^{(w)}_t}{T-t}.
\]
Then $\Sst(B,T)\le Be^{-d_T}$, so $\Bst(T,s)\ge s\,e^{d_T}$.
\end{enumerate}
\end{theorem}

\begin{proof}
(1) Fix a maximising $t$. If every birth produced an offspring whose $V$ exceeds the larger $V$ of its parents by at most $k_T-1$, then by induction over generations every individual of generation $t+j$ would have $V\le U_t+j(k_T-1)$, and $U_t+(T-t)(k_T-1)<2C$. So success forces a birth with increase at least $k_T$ over the larger parent.

Given parents $x,y$, let $n$ be the number of pairs (parent, chromosome) with $n_c=1$, and let $X$ be the number of these pairs that transmit. Homozygous pairs contribute deterministically, and
\[
V(z)-\tfrac12\big(V(x)+V(y)\big)=X-\tfrac n2 .
\]
An increase of at least $k_T$ over the larger parent forces $X-n/2\ge k_T$, i.e.\ $X\ge k_T+\lceil n/2\rceil$. Since $X$ is a sum of independent Bernoulli variables with parameters at most $q_{\max}$, it is stochastically dominated by $\Bin(n,q_{\max})$, and $n\le2C$. Apply \cref{lem:perbirth}, and add \cref{prop:stackmin}.

(2) With $V_w=\sum_cw_cn_c$, the ancestry argument gives $V_w\le U^{(w)}_t$ in generation $t$, and as in (1) success forces a birth with $V_w(z)-\max(V_w(x),V_w(y))\ge d_T$. For a heterozygous pair, $Y\sim\mathrm{Bernoulli}(q_c)$ satisfies
\[
\EE\,e^{w_c(Y-1/2)}=(1-q_c)\tfrac{q_c}{1-q_c}+q_c\tfrac{1-q_c}{q_c}=1,
\]
and homozygous pairs contribute $0$. Hence $\EE[\exp(V_w(z)-\tfrac12(V_w(x)+V_w(y)))\mid x,y]=1$. By Markov's inequality, the required increase has conditional probability at most $e^{-d_T}$. Apply \cref{lem:perbirth}.
\end{proof}

\begin{theorem}[Order of the stacking cost]\label{thm:stackTheta}
In the stacking model let $q_c\in[q_-,q_+]\subset(0,\tfrac12)$ for all $c$, let $0<s<1$ be fixed, and write $T=T_{\min}+\Delta$. Then, uniformly in $C\ge2$ and $\Delta\ge0$,
\[
\log\Bst(T,s)=\Theta\Big(\log C+\frac{C}{\Delta+1}\Big),
\]
with constants depending only on $q_\pm$ and $s$. In particular, a budget polynomial in $C$ is possible if and only if $\Delta=\Omega(C/\log C)$.
\end{theorem}

\begin{proof}
\emph{Lower bound.} Take $t_0=\lfloor\log_2C\rfloor$ in \cref{thm:stackLB}(2). At most $2^{t_0-1}\le C/2$ weights enter $U^{(w)}_{t_0}$, so $2W-U^{(w)}_{t_0}\ge C\,w_{\min}$ with $w_{\min}=2\ln((1-q_+)/q_+)>0$. Moreover $T-t_0\le\Delta+2$. Hence $d_T\ge w_{\min}C/(\Delta+2)$. Combine with $\Bst\ge C$.

\emph{Upper bound.} Let $n=\min\{C,1+\lfloor\Delta/2\rfloor\}$ and split the chromosomes into $n$ consecutive groups of sizes at most $b=\lceil C/n\rceil$.
\begin{enumerate}
\item Make each group homozygous by a balanced tree on its founders followed by one selfing. This takes at most $\lceil\log_2b\rceil+1$ generations.
\item For $\ell=2,\dots,n$ and each run of $\ell$ consecutive groups, cross the two homozygous lines of the overlapping runs of length $\ell-1$, which omit the first and the last group respectively. Both parents are homozygous, so the offspring is obtained with probability $1$. It is homozygous on the $\ell-2$ shared groups and heterozygous on the two end groups.
\item Self this offspring, requiring the two end groups to become homozygous.
\end{enumerate}
Each length takes two generations, so the total is at most $\lceil\log_2b\rceil+1+2(n-1)\le T_{\min}+\Delta$. There are at most $N=C+n(n-1)$ steps, and each succeeds per birth with probability at least $q_-^{4b}$, since it requires at most $2b$ heterozygous chromosomes to be transmitted twice. Allocating $\lceil q_-^{-4b}\ln(N/(1-s))\rceil$ births per step gives success at least $s$ and $\log B=O(\log C+b)=O(\log C+C/(\Delta+1))$.
\end{proof}

\begin{proposition}[First-order constant at $T_{\min}$]\label{prop:stackexact}
In the stacking model, if $C$ is a power of $2$ and $p=\prod_cq_c^2$, then for fixed $s$
\[
\Bst(T_{\min},s)=(1+o(1))\,\frac{-\ln(1-s)}{\prod_cq_c^2}\qquad(C\to\infty).
\]
\end{proposition}

\begin{proof}
Let $C=2^k$, so $T_{\min}=k+1$. The parents of a successful birth have generation at most $k$, so $V\le U_k=C$. Since each must transmit all $C$ chromosomes, each has exactly one copy of each. Every birth that can succeed therefore succeeds with conditional probability exactly $p$, and \cref{lem:perbirth} gives $\Bst\ge H_s(p)$.

Conversely, a balanced tree produces a carrier with one copy of every chromosome in $C-1$ steps, each with per-birth success probability at least $\sqrt p$. Driving the failure probability of this stage below $1/C$ costs $O(C\log C/\sqrt p)=o(1/p)$ births, because $\sqrt p\le2^{-C}$. For $C$ large enough that $s/(1-1/C)<1$, selfing the carrier with $\lceil H_{s/(1-1/C)}(p)\rceil=(1+o(1))H_s(p)$ births completes the construction, and $H_s(p)=(1+o(1))(-\ln(1-s))/p$ as $p\to0$.
\end{proof}

\subsection{An explicit overlapping-interval schedule}

The upper bound in \cref{thm:stackTheta} has a version with single chromosomes that is efficient for moderate $C$. Order the chromosomes $1,\dots,C$. For an interval $[i,j]$ consider three kinds of individual:
\begin{itemize}
\item $H_{i,j}$ is homozygous on $[i,j]$;
\item $R_{i,j}$ is homozygous on $[i,j-1]$ and heterozygous at $j$;
\item $X_{i,j}$ is heterozygous at $i$ and $j$ and homozygous strictly inside.
\end{itemize}
Every parent is required to transmit all target chromosomes of its interval. The construction proceeds as follows:
\begin{itemize}
\item $H_{i,i}=F_i$, and $X_{i,i+1}=F_i\times F_{i+1}$ with probability $1$.
\item For length $\ell=j-i+1\ge3$: $X_{i,j}=R_{i,j-1}\times R_{i+1,j}$, with probability $q_{j-1}q_j$.
\item For length $\ell\ge2$: $R_{i,j}=X_{i,j}\times H_{i,j-1}$, with probability $q_iq_j$.
\item For length $\ell\ge2$: $H_{i,j}$ is the self of $R_{i,j}$, with probability $q_j^2$.
\end{itemize}

\begin{proposition}[Overlapping-interval stacking]\label{prop:intervals}
The schedule above produces $H_{1,C}$ in $2C-1$ generations. The individuals $X$, $R$, $H$ of length $\ell\ge2$ have generations $2\ell-3$, $2\ell-2$, $2\ell-1$. The schedule has $C-1$ deterministic steps and $(C-1)(3C-2)/2$ steps of the form $q_aq_b$. With $q=\min_cq_c$, its expected cost is at most $C-1+(C-1)(3C-2)/(2q^2)$.

For $2\le\ell_0\le C$ a compressed variant runs the rules up to $X$ of length $\ell_0$. It then forms $X_{i,j}=X_{i,j-1}\times X_{i+1,j}$ for $\ell=\ell_0+1,\dots,C$, with probability $q_iq_{j-1}q_{i+1}q_j$ and one generation per length, and finally selfs $X_{1,C}$, with probability $q_1^2q_C^2$. It uses $\ell_0+C-2$ generations.
\end{proposition}

\begin{proof}
For $X_{i,j}=R_{i,j-1}\times R_{i+1,j}$:
\begin{itemize}
\item chromosome $i$ comes only from the first parent, which is homozygous there;
\item chromosome $j$ comes only from the second parent, which must transmit its single copy;
\item chromosome $j-1$ must be transmitted by the first parent, and the second parent is homozygous there;
\item all others are homozygous in both parents.
\end{itemize}
This gives probability $q_{j-1}q_j$ and the stated genotype. The steps for $R$ and $H$ are checked in the same way. In the compressed step, the first parent is heterozygous at $i$ and $j-1$ and the second at $i+1$ and $j$. Coinciding indices give the factor $q_{i+1}^2$ when $\ell=3$. The generation counts follow by induction on $\ell$. Counting intervals gives $\sum_{\ell=3}^{C}(C-\ell+1)=(C-1)(C-2)/2$ steps of type $X$ and $C(C-1)/2$ steps each of types $R$ and $H$.
\end{proof}

\begin{example}[$C=10$, $q_c=0.1$, $s=0.95$]\label{ex:stack10}
\Cref{tab:stack10} compares \cref{thm:stackLB}(1) with explicit schedules. Hard budgets use $n_v=\lceil\ln((1-s)/(Ep_v))/\ln(1-p_v)\rceil$ births for a step of probability $p_v$, where $E=\sum_v1/p_v$. This guarantees success at least $s$ by a union bound over steps.
\begin{itemize}
\item For $T=19$ the schedule is the full schedule of \cref{prop:intervals}.
\item For $15\le T\le18$ it is the compressed variant with $\ell_0=T-8$.
\item For $T=5=T_{\min}$ it is the following schedule:
  \begin{enumerate}
  \item cross $F_a\times F_{a+1}$ and $F_{a+2}\times F_{a+3}$ for $a=1,4,7$;
  \item intercross each pair to obtain carriers of $[1,4]$, $[4,7]$ and $[7,10]$;
  \item cross $[1,4]\times[4,7]$ and $[4,7]\times[7,10]$;
  \item cross the two results, which is homozygous on $[4,7]$;
  \item self.
  \end{enumerate}
  Its steps require $0,4,8,12$ and $12$ heterozygous transmissions.
\end{itemize}
At $T=5$, $k_T=6$, and $\rho_T=\Theta(q^{12})$ as $q\to0$, so $\Bst(5,s)=\Theta(q^{-12})$ for fixed $s$. Between the minimum and $19$ generations the cost falls by eight orders of magnitude. For $15\le T\le18$ lower and upper bounds are within a factor $15$ (hard budgets), but for $T\ge19$ the lower bound drops to $299$ because $k_T=1$. Closing this gap is open.
\begin{table}[h]
\centering
\caption{Stacking $C=10$ chromosomes with $q_c=0.1$ and $s=0.95$.}\label{tab:stack10}
\begin{tabular}{rrrr}
\toprule
$T$ & lower bound (\cref{thm:stackLB}) & schedule, expected births & schedule, hard budget\\
\midrule
5 & $2.36\times10^{12}$ & $2.00\times10^{12}$ & $7.38\times10^{12}$\\
15 & 29{,}956 & 79{,}509 & 446{,}310\\
16 & 29{,}956 & 50{,}709 & 282{,}999\\
17 & 29{,}956 & 31{,}609 & 183{,}973\\
18 & 29{,}956 & 22{,}209 & 139{,}936\\
$\ge19$ & 299 & 12{,}609 & 98{,}289\\
\bottomrule
\end{tabular}
\end{table}
\end{example}

\begin{remark}[Use in the general model]
The schedules of this section serve as the stacking stage of a complete protocol. Each chromosome is first assembled in parallel, for instance by the constructions of \cref{sec:generations} or a cover-based merge tree, and fixed to a homozygous donor line. The donors are then stacked as above, with transmission probabilities at least $q_c$. The total number of generations is the time needed to obtain all donors plus the stacking time. Since stacking with polynomial cost needs only $O(C)$ generations, rather than the roughly $C^2/2$ generations of adding one chromosome at a time with single-chromosome backcrosses, the generation axis of the complete problem is governed by the per-chromosome assembly depth plus about $2C$ generations.
\end{remark}

%% file: sec_design.tex
\section{Design problems for a given founder panel}\label{sec:design}

The bounds above take the target $\tau$ as given. In applications $\tau$ is itself chosen, for example by assigning to each genomic block the founder haplotype with the best predicted value. This section records exact algorithms for three design problems that arise.

Let $\mathrm{match}[f,i]\in\{0,1\}$ indicate that founder haplotype $f\in\{1,\dots,L\}$ agrees with $\tau$ at marker $i$ of a fixed chromosome with markers $1,\dots,M$. For a set $W$ of consecutive gaps, let $r(W)$ be the probability that a gamete switches an odd number of times in $W$. Under independence, $r(W)=\tfrac12\big(1-\prod_{g\in W}(1-2r_g)\big)$; under the Haldane map, $r(W)=\tfrac12(1-e^{-2w})$ for genetic length $w$ in Morgans.

\subsection{Optimal fragment covers}

A \emph{run} of $f$ is a maximal interval $[a,b]$ with $\mathrm{match}[f,i]=1$ for all $i\in[a,b]$. A \emph{cover} is a sequence of runs $R_k=(f_k,[a_k,b_k])$, $k=1,\dots,s$, with
\[
a_1=1,\qquad b_s=M,\qquad a_k<a_{k+1}\le b_k+1,\qquad b_{k+1}>b_k.
\]
Switching from $f_k$ to $f_{k+1}$ at any gap $x\in W_k:=\{a_{k+1}-1,\dots,b_k\}$ produces a haplotype that agrees with $\tau$ on $[a_k,b_{k+1}]$. We call $W_k$ the \emph{junction window}. Fix any non-increasing cost function $\kappa$, for example $\kappa(W)=1/r(W)$, the expected number of gametes until a switch in $W$ (up to the factor $2$ for direction). The \emph{cost} of the cover is $\sum_{k<s}\kappa(W_k)$.

\begin{lemma}\label{lem:maxruns}
Consider any partition of the chromosome into consecutive pieces, each carried by some founder, with junction windows defined in the same way. Its cost is at least the cost of some cover by maximal runs.
\end{lemma}

\begin{proof}
Enlarge each piece to the maximal run of the same founder that contains it. Windows can only grow, and $\kappa$ is non-increasing. If an enlarged run now contains its successor, delete the successor; this removes one term and merges two windows into a superset of the remaining one.
\end{proof}

\begin{theorem}[Optimal cover]\label{thm:optcover}
A cover of minimum cost can be computed exactly in $O(RL)$ time, where $R$ is the number of runs, by the following recursion over runs in order of right endpoint:
\[
V(R)=\begin{cases}0,&a_R=1,\\ \displaystyle\min_{P}\big[V(P)+\kappa(\{a_R-1,\dots,b_P\})\big],&a_R>1,\end{cases}
\]
where $P$ ranges over runs with $a_P<a_R\le b_P+1$ and $b_P<b_R$. The optimum is $\min\{V(R):b_R=M\}$.
\end{theorem}

\begin{proof}
The cost is additive along the cover, and the term contributed by the last junction depends only on the last two runs, so the recursion is a shortest-path computation in a directed acyclic graph ordered by right endpoints. A feasible predecessor $P$ of $R$ satisfies $a_P\le a_R-1\le b_P$, i.e.\ it contains marker $a_R-1$. Each founder has at most one run containing a given marker, so there are at most $L$ candidates. Optimality over all partitions follows from \cref{lem:maxruns}.
\end{proof}

\begin{remark}
The minimum number of pieces $s_c$ (\cref{lem:packing}) is attained by the greedy cover that always extends as far as possible. The greedy cover tends to produce narrow junction windows, because each run is used up to its very end. \Cref{thm:optcover} trades a larger number of junctions for wider windows. A cover cost does not by itself bound $\Sst$ for all strategies; the strategy-free statements are \cref{thm:fragment,thm:A}.
\end{remark}

\subsection{Recombination-aware choice of block haplotypes}

Partition the genome into blocks $1,\dots,K$. Choosing founder $h_b$ in block $b$ yields value $v_{b,h_b}$. Switching from $f$ in block $b-1$ to $g$ in block $b$ costs a price $\pi_b(f,g)\ge0$. Natural choices are $\pi_b(f,f)=0$, and $\pi_b(f,g)=\kappa(W)$ otherwise, where $W$ is the set of gaps around the boundary on which $f$ and $g$ agree.

\begin{proposition}\label{prop:viterbi}
For every $\lambda\ge0$, the recursion
\[
V_b(g)=v_{b,g}+\max_f\big[V_{b-1}(f)-\lambda\,\pi_b(f,g)\big]
\]
computes $\max_h\big[\sum_bv_{b,h_b}-\lambda\sum_b\pi_b(h_{b-1},h_b)\big]$ exactly. Varying $\lambda$ traces the convex hull of the value--price Pareto frontier.
\end{proposition}

\begin{proof}
The objective is a sum of terms each depending on at most two consecutive choices, so this is the Viterbi recursion. The Pareto statement is the standard Lagrangian property.
\end{proof}

\subsection{Which junctions to remove by editing}

Suppose each required junction $j\in J$ can be removed, for example by editing one flank to the target allele, at unit cost. Write $J\setminus E$ for the junctions that remain after removing a set $E$.

\begin{proposition}[Cold-first editing]\label{prop:edits}
Let a success bound have product form $\bar S(E)=\prod_{j\in J\setminus E}\psi(r_j)$, with $\psi$ non-decreasing and taking values in $(0,1]$; \cref{cor:junction} and \cref{thm:fragment} with singleton fragments are examples. Among all $E$ with $\bar S(E)\ge s$, a set of minimum size is obtained by removing junctions in increasing order of $r_j$ until the bound reaches $s$.
\end{proposition}

\begin{proof}
For a fixed size $|E|$, the product is maximised by removing the $|E|$ smallest factors, i.e.\ the junctions with the smallest $r_j$.
\end{proof}

\begin{remark}
The second-moment bound of \cref{thm:A} is not of product form. Its term $\mu^2/(\mu+2D)$ decreases in $D$, so removing a cold junction instead of a warm one need not reduce the bound monotonically. \Cref{prop:edits} should therefore be applied with product-form bounds. When editing costs differ between junctions, even the additive surrogate $\sum_{j\notin E}(1-r_j/2)^{2B}\le c$ contains the $0$--$1$ knapsack problem as a special case, so the weighted problem is NP-hard.
\end{remark}

%% file: sec_extensions.tex
\section{Extensions: two-tier designs, doubled haploids and polyploids}\label{sec:extensions}

\subsection{Augmenting the founder panel}

Write $\Sst_{\cH_0}(B)$ and $\Bst_{\cH_0}$ to make the founder panel explicit.

\begin{lemma}[Panel monotonicity and composition]\label{lem:panel}
\begin{enumerate}
\item If $\cH_0\subseteq\cH_0'$, then $\Sst_{\cH_0'}(B)\ge\Sst_{\cH_0}(B)$ for every $B$. Every missing fragment for $\cH_0'$ is a missing fragment for $\cH_0$, the minimum cover sizes satisfy $s_c'\le s_c$, and the optimal cover cost of \cref{thm:optcover} does not increase.
\item Suppose some strategy with budget $B_1$ produces, with probability at least $s_1$, an individual $x$ with homologs $(\xi,\xi')$. Suppose further that, for every such $x$, some strategy with panel $\cH_0\cup\{\xi,\xi'\}$ and budget $B_2$ produces $(\tau,\tau)$ with probability at least $s_2$. Then $\Sst_{\cH_0}(B_1+B_2)\ge s_1s_2$.
\end{enumerate}
\end{lemma}

\begin{proof}
(1) A strategy for $\cH_0$ is admissible for $\cH_0'$, since it can simply ignore the extra founders. The combinatorial statements hold because adding haplotypes can only turn missing fragments into present ones and can only add runs.

(2) Run the first strategy. On success, keep $x$ and run the second strategy, treating $x$ as a founder. Its gametes have the law assumed for founders, by (M3).
\end{proof}

\subsection{Single-locus introgression costs do not grow with the genome}

Let $R$ be a homozygous recipient and $D$ a homozygous donor that differs from $R$ at a target locus $\ell$ on chromosome $c$. Fix a tolerated drag: the target $\tau$ equals $R$ outside an interval $W=[w_-,w_+]\ni\ell$ and equals $D$ at $\ell$; inside $W$ either allele is accepted. Let $W_-$ (resp.\ $W_+$) be the set of gaps between $w_-$ and $\ell$ (resp.\ between $\ell$ and $w_+$) at which $R$ and $D$ have identical source content, so that a switch there creates no unwanted donor allele. Write $r_\pm=r(W_\pm)$ for the probability of an odd number of switches in $W_\pm$. Assume independent intervals, and write $\pi_c=\tfrac12\prod_{g\in G_c\setminus W}(1-r_g)$ and $\pi_{\neq c}=\prod_{c'\neq c}\tfrac12\prod_{g\in G_{c'}}(1-r_g)$.

\begin{proposition}[Introgression cost]\label{prop:introgression}
\begin{enumerate}
\item \emph{Lower bound.} For every strategy, the junction sets of $\tau$ on the two sides of $\ell$ are disjoint missing-fragment interiors contained in $W_-$ and $W_+$. Hence
\[
\Sst(B)\le\big[1-(1-r_-)^{2B}\big]\big[1-(1-r_+)^{2B}\big]
\]
in the independent model, and \cref{thm:A} applies with the two junctions $W_\pm$ under arbitrary interference.
\item \emph{Upper bound.} The following backcross scheme succeeds with probability at least $1-\delta$:
\begin{itemize}
\item cross $D\times R$;
\item backcross the $F_1$ to $R$, selecting a gamete with exactly one odd switch set in $W_-$ and none elsewhere;
\item backcross the selected individual to $R$, selecting one odd switch set in $W_+$;
\item self the result to homozygosity.
\end{itemize}
It uses
\[
B=O\Big(\frac{\log(1/\delta)}{\pi_c\,\pi_{\neq c}}\Big(\frac1{r_-}+\frac1{r_+}\Big)\Big)
\]
births. The constants depend on the genome only through $\pi_c\pi_{\ne c}\ge2^{-C}\prod_{g\in G}(1-r_g)\ge2^{-C}4^{-\Lambda}$, where $\Lambda=\sum_gr_g$; the last inequality uses $-\ln(1-r)\le2(\ln2)r$ for $r\le1/2$. For a fixed genetic map, $\Lambda$ is bounded independently of the number of markers.
\end{enumerate}
In particular, for fixed genetic length and chromosome number, the cost of introgressing one validated locus is $\Theta(1/\min(r_-,r_+))$ up to constants, whatever the marker density $m$.
\end{proposition}

\begin{proof}
(1) $\tau$ restricted to $\{w_-,\dots,\ell\}$ contains, after deleting any gaps at which $R$ and $D$ already agree, a missing fragment whose interior meets only $W_-$, and similarly on the right. Apply \cref{thm:fragment} or \cref{thm:A}.

(2) In the first backcross, the required $F_1$ gamete starts on $D$ on chromosome $c$, switches an odd number of times in $W_-$ and nowhere else on $c$, and is pure $R$ on all other chromosomes. Its probability is at least $r_-\,\pi_c\,\pi_{\neq c}$ up to a constant factor. The second step is the same with $W_+$. Selfing a single carrier yields the homozygote with probability $\ge c\,\pi_c^2\pi_{\ne c}^2$. Allocate $\lceil\ln(3/\delta)/p\rceil$ births to each step with success probability $p$.
\end{proof}

\begin{corollary}[Two-tier principle]\label{cor:twotier}
Let $\tau^\star$ be a genome-wide target and $\ell$ a locus at which $\tau^\star$ carries an allele absent from the founder line chosen to carry the surrounding background. Consider two designs:
\begin{itemize}
\item[(a)] assemble $\tau^\star$ directly;
\item[(b)] first introgress the allele at $\ell$ into that founder (\cref{prop:introgression}), then assemble $\tau^\star$ from the augmented panel.
\end{itemize}
By \cref{lem:panel}, (b) never needs more junctions or fragments than (a) in its second stage, and its first stage costs $\Theta(1/\min(r_-,r_+))$ independently of the remaining genome. By contrast, \cref{cor:junction} gives $s\le\exp(-|J|(1-\bar r)^{2B})$ with $\bar r=\max_{j\in J}r_j$. Hence any design whose target has $|J|$ required junctions needs at least
\[
\frac{\ln|J|-\ln(-\ln s)}{-2\ln(1-\bar r)}\ \approx\ \frac{\ln|J|-\ln(-\ln s)}{2\bar r}
\]
births, for every strategy and every number of generations. Hence, whenever the validated locus explains a value gain comparable to that of the polygenic remainder, the first tier has the higher value per birth by a factor that grows at least logarithmically in the number of junctions of the second tier.
\end{corollary}

\begin{remark}
The value side, i.e.\ how much of the predicted gain is real, is not part of this mathematical statement. It must be estimated out of sample, because selecting the block-wise optimum of noisy effect estimates inflates in-sample predictions (``winner's curse''). The corollary only compares costs once values have been estimated.
\end{remark}

\subsection{Doubled haploids}

A \emph{doubled-haploid (DH) birth} takes a single gamete of a chosen parent and returns the homozygote $(H,H)$. It costs one unit of budget and one meiosis. Let a strategy perform $B_s$ sexual births and $B_d$ DH births, i.e.\ $M=2B_s+B_d$ meioses.

\begin{proposition}\label{prop:DH}
\Cref{thm:fragment,thm:A}, \cref{prop:IE} and the upper bound in \cref{thm:threshold} remain valid with $2B$ replaced by $M=2B_s+B_d$. In the benchmark model, with DH births only, the number of births satisfies
\[
\Bst_{\mathrm{DH}}(s)\ge\frac{2m}{\lambda}\big[\ln m-\ln(-\ln s)-o(1)\big],
\]
which is twice the bound for sexual births. Selfing an $F_1$ is replaced by taking DH lines from the $F_1$, which attains the junction-collection threshold in meioses.
\end{proposition}

\begin{proof}
All proofs count gametes. The coupling (\cref{lem:coupling}), the first-formation lemma, the designated-direction argument and the moment computations apply to each gamete regardless of whether it is paired with a second gamete or doubled. A DH birth consumes one gamete, so $2B$ becomes $M$. In the benchmark model, only DH births means $M=B_d$, and \cref{thm:threshold} gives $\lambda M/m\ge\ln m-\ln(-\ln s)-o(1)$. Moreover, a DH from the $F_1$ forms a target junction exactly when its single gamete hits it, as for one gamete of a selfed $F_1$.
\end{proof}

DH technology therefore does not reduce the number of meioses that recombination requires. What it saves is generations: a target haplotype becomes homozygous in the same generation in which it is formed, which removes the final selfing and halves the depth contributed by the last merge in the constructions of \cref{sec:generations}. Its price is that each birth yields only one recombinant gamete.

\subsection{Polyploids with disomic inheritance}

In allopolyploids with strictly bivalent, homologous pairing, for example hexaploid wheat with the \emph{Ph1} locus suppressing homoeologous pairing, each subgenome chromosome segregates like a diploid chromosome. The model of \cref{sec:model} then applies with $C$ equal to the total number of chromosomes ($21$ for wheat) and with the target specified on every subgenome. All results of \cref{sec:lower,sec:interference,sec:design} hold verbatim, since they never use the number of chromosomes. Polysomic inheritance (autopolyploids) changes the gamete law and is not covered.

%% file: sec_discussion.tex
\section{Discussion and open problems}\label{sec:discussion}

\subsection*{What the bounds say}
\begin{enumerate}[leftmargin=*]
\item The resource that controls assembly is not the number of required junctions; it is the family of \emph{missing fragments} and the recombination available inside them (\cref{thm:fragment,lem:packing,ex:pairs-weak}).
\item Direction matters: only one switching direction can create a new target pair, which halves the effective rate. This doubles the leading constant of the covering threshold, from $m\ln m/(2\lambda)$ to $m\ln m/\lambda$ (\cref{thm:A,thm:threshold}).
\item Interference enters only through pairwise joint switch probabilities (\cref{thm:A}). For realistic Gamma interference it barely changes the bound (\cref{tab:cert}). Marginal maps alone, however, cannot support any $\Omega(m\log m)$ conclusion (\cref{prop:allswitch}). Models that mix an interfering and a non-interfering pathway \cite{HousworthStahl2003} also enter \cref{thm:A} through their pairwise probabilities.
\item Generations and births trade off sharply. With $T$ fixed, the cost is $\exp\big(\Theta(m\log m)/(2^{T-1}-1)\big)$. With $T=c\log_2m$ generations and $c>1$ fixed, the budget exponent is $\Phi(c)=\max\{2,3-3(c-1)/(\alpha-1)\}$. Budgets below $m^{2}$ require $\Omega((\log m)^2)$ generations. At the integer endpoint $T=\lfloor\log_2m\rfloor$ the exponent oscillates.
\item With several chromosomes, a second trade-off appears: finished chromosomes must be stacked. Near the minimal number of generations, many of them must be transmitted intact from heterozygotes in a single gamete, which costs $\exp(\Theta(C/(T-T_{\min}+1)))$ in the stacking model (\cref{thm:stackTheta}). Overlapping intervals, which keep all but two chromosomes homozygous at every step, remove this cost after about $2C$ generations (\cref{prop:intervals}). By comparison, adding one chromosome at a time and restoring the others by single-chromosome backcrosses uses about $C^2/2$ generations.
\end{enumerate}

\subsection*{Open problems}
\begin{enumerate}[leftmargin=*]
\item \Cref{prob:H}: is $\Bst=m(\log m)^{O(1)}$ with unlimited generations?
\item The exact budget exponent at $c=1$; \cref{thm:Phi,thm:endpoint} only bracket it. The sharp constants in the super-polynomial regime $0<c<1$.
\item The complexity of computing the minimax bottleneck, or the optimal expected budget, for general founder panels and non-uniform maps.
\item A generation-dependent lower bound for the general multi-chromosome model that is as strong as \cref{thm:stackLB}. \Cref{prop:Dbound} is informative only within a few generations of $T_{\min}$, because recombination can in principle rebuild a target chromosome from partial copies, and the stacking model excludes this. In the stacking model itself, it remains to close the gap between \cref{thm:stackLB} and \cref{prop:intervals} for $T\ge 2C-1$, which is a factor of about $40$ in expected births at $C=10$, $q=0.1$.
\item A strategy-free lower bound that interpolates between \cref{thm:fragment}, which is strategy-free but direction-blind, and the path costs of \cref{thm:optcover}.
\end{enumerate}

\subsection*{Relation to the literature}
Servin et al.~\cite{Servin2004} and Hospital and Charcosset \cite{Hospital1997} compute success probabilities and population sizes for prescribed schemes. Canzar and El-Kebir \cite{Canzar2011,ElKebir2015} optimise crossing schedules by mathematical programming and note that minimising total population size is computationally open. Davis et al.~\cite{Davis2023,Davis2025} minimise generations and crossings under a deterministic one-crossover-per-gamete model, reducing the problem to minimum fragment covers and balanced binary trees. Han et al.~\cite{Han2021} use Markov decision processes for resource allocation in introgression. Our results complement these works with bounds over all adaptive strategies, in which every birth is charged.

%% file: sec_appendix.tex
\section{Interval-arithmetic certification of \texorpdfstring{\cref{tab:cert}}{Table 1}}\label{app:cert}

\emph{Claim.} For each $(m,\nu)$ in \cref{tab:cert}, the bound $\bar S(B)$ of \cref{thm:A} satisfies $\bar S(B^\dagger-1)<0.95\le\bar S(B^\dagger)$. Since $\Sst$ is non-decreasing in $B$, this proves $\Bst(0.95)\ge B^\dagger$, and shows that $B^\dagger$ is exactly the threshold of the bound.

\emph{Method.} All quantities are enclosed in intervals with $60$ significant decimal digits, rounding lower ends down and upper ends up. Only the four field operations are used.
\begin{enumerate}[leftmargin=*]
\item The spacing $d$ is fixed by a floating-point bisection on $r(d)=1/m$. The certificate concerns this exact $d$, and $r(d)$ is enclosed rigorously, with relative width below $3\times10^{-14}$.
\item The matrix exponential is computed by uniformisation, $e^{Qd}=e^{-\Lambda d}\sum_{k\ge0}\frac{(\Lambda d)^k}{k!}P^k$ with $P=I+Q/\Lambda$ entrywise non-negative. The truncated tail is bounded explicitly and added to each entry's interval.
\item $e^{-x}$ is evaluated by its Taylor series with a remainder bound, after halving the argument and squaring back.
\item Powers $a^{2B}$ are computed by repeated squaring of intervals.
\item $\mu_B$, $D_B$ and both terms of \cref{eq:thmA} are combined in interval arithmetic. For equally spaced gaps, $D_B=\sum_{k=1}^{m-2}(m-1-k)\big(1-r+p(k)/2\big)^{2B}$ with $p(k)$ from \cref{prop:phase}.
\end{enumerate}

\emph{Outcome.} All $28$ cases are certified. At $B^\dagger-1$, the largest upper end of $\bar S$ over $\nu$ is
\begin{itemize}
\item $0.94838$ for $m=10$;
\item $0.94975$ for $m=100$;
\item $0.94999964$ for $m=1000$;
\item $0.94999703$ for $m=10^4$.
\end{itemize}
At $B^\dagger$, every enclosure lies above $0.95$. The interval widths are far below the margins.